\documentclass[twocolumn,amsmath,times]{aastex702}
\newcommand{\epfxt}{\textup{EP/FXT}}
\newcommand{\chandra}{\textup{Chandra}}
\newcommand{\erosita}{\textup{eROSITA}}
\newcommand{\Lbol}{L_{\rm bol}}
\newcommand{\Rbol}{R_{\rm bol}}
\newcommand{\RX}{R_X}
\newcommand{\kX}{K_X}
\newcommand{\tff}{\tau_{\rm ff}}

\newcommand{\NH}{N_{\rm H}}
\newcommand{\NeFFA}{N_e^{\rm FFA}}
\newcommand{\Hab}{({\rm H}\alpha/{\rm H}\beta)_{\rm b}}

\shorttitle{X-ray--Balmer Coupling and Radio in LRDs}
\shortauthors{An and Chen}
\begin{document}
\title{Nuclear X-ray--Balmer coupling and parsec-scale radio decoupling in local little red dot analogs}
\author[orcid=0000-0003-4341-0029]{Tao An}
\affiliation{Department of Astronomy, University of Science and Technology of China, Hefei, Anhui 230026, China}
\email[show]{antao2008@ustc.edu.cn}
\author[orcid=0009-0004-9950-9807]{Shi-Jiang Chen}
\affiliation{Department of Astronomy, University of Science and Technology of China, Hefei, Anhui 230026, China}
\email{csj666@mail.ustc.edu.cn}
\correspondingauthor{Tao An}
\begin{abstract}
Little red dots (LRDs) discovered by the James Webb Space Telescope may trace early black hole growth shrouded by dense gas, yet most remain undetected in X-rays and radio. Using 44 local analogs, nine with pointed X-ray observations, we probe nuclear gas and outflows from the $10^{-5}$~pc corona and $10^{-2}$~pc broad-line region (BLR) to $>1$~pc radio plasma. Across seven analogs with broad-line Balmer decrement constraints, rest-frame 2--10~keV output relative to expectation drops from a 0.33~dex excess to a $\ge 2.28$~dex deficit as the decrement rises, matching the Balmer-break trend. Radio efficiency shows no monotonic trend with Balmer diagnostics or X-ray weakness. Instead, the moderately obscured, X-ray-weak J0923+4157 and J1200+3312 are the most radio-efficient of eight detections, consistent with compact free--free absorption, parsec-scale breakout, and fading. Their rest-frame 190~MHz emitters exceed 1~pc in radius, persist for decades in J0923+4157, and carry minimum leptonic energies of $(1\text{--}7)\times 10^{51}$~erg, comparable to or exceeding BLR gas binding energy. These sizes, lifetimes, and energies require either non-spherical or patchy covering (leaving an escape path away from the X-ray sight line), or continual rebuilding of a closed shell on dynamical timescales, implying super-Eddington mass supply in J0923+4157 and either circulating flows or 1--2~dex revisions to nominal $L_{\rm bol}$ or $M_{\rm BH}$ in sub-Eddington J1200+3312. Radio-undetected analogs remain compatible with envelope confinement.
\end{abstract}

\section{Introduction}
\label{sec:intro}

Little red dots (LRDs) are compact sources discovered at $z\gtrsim4$ with V-shaped spectra and broad Balmer lines \citep{2024ApJ...963..129M,2024ApJ...964...39G}. Most high-redshift LRDs are individually undetected in X-rays, and even deep stacks often yield only upper limits, suggesting weaker X-ray emission than expected for typical type~1 AGN \citep{2024ApJ...974L..26Y,2025MNRAS.538.1921M,2025ApJ...989L..30S}. Deep radio stacks likewise yield non-detections \citep{2026A&A...706A.372M}. Their Balmer breaks, Balmer absorption, and large broad-line Balmer decrements point to dense gas around the black hole \citep{2025ApJ...980L..27I,2026Natur.656..329N,2026NatAs..10.1261I,2026arXiv260604711C}. Such gas can attenuate coronal X-rays through photoelectric absorption and Compton scattering \citep{2025MNRAS.538.1921M,2025ApJ...980L..27I} and suppress compact low-frequency radio emission through free--free absorption \citep{2026A&A...706A.372M,2026arXiv260920913T}, while super-Eddington accretion can also weaken the corona intrinsically \citep{2024ApJ...976...96P,2024ApJ...976L..24M}.

cTwo competing pictures explain the distribution and origin of this dense gas. In \textit{inclination models}, LRDs are anisotropic super-Eddington flows viewed near edge-on without an enclosing cocoon \citep{2026A&A...714A.276M,2026ApJ..1010..232Z}. Spectropolarimetry of the local LRD J1025+1402 reveals broken axial symmetry \citep{2026arXiv260728715D} that has been modeled with a high-inclination scattering flow and circumnuclear dust \citep{2026arXiv260906239M}. Conversely, the sixfold higher H$\alpha$ luminosities of LRDs relative to unobscured little blue dots disfavor pure orientation and point to distinct physical regimes \citep{2026arXiv260821522B}. In \textit{envelope models}, a high-covering-factor gas cocoon shrouds the nucleus \citep[e.g.,][]{2025MNRAS.544.3407K,2026NatAs..10.1261I,2026ApJ..1000L...4C} and disperses once gas inflow falls below the black hole demand \citep{2026arXiv261020709W}, with X-ray-detected transitional systems at $z\simeq3$ such as the ``X-Ray Dot'' (XRD) and the ``Forges'' interpreted as clearing phases \citep{2026ApJ..1000L..18H,2026NatAs..10.1372F}. Because X-rays and broad Balmer lines probe only sub-parsec gas along the line of sight, optical and X-ray data alone neither separate orientation from envelope dispersal nor constrain the global covering geometry of the gas.

Local LRD analogs (LLRDs) at $z<1$ allow joint X-ray, optical, and radio measurements of individual objects from coronal to parsec scales \citep{2025ApJ...980L..34L,2026ApJ...997..364L,2026A&A...709L..11D}. Using the Follow-up X-ray Telescope (FXT) aboard \textup{Einstein Probe} (\epfxt{}), \citet{2026ApJ..1012L...7C} found larger Balmer decrements and breaks in X-ray-weak V-shaped broad-line Green Pea galaxies (VBLGPs) than in X-ray-normal ones. Radio studies identified a persistent, variable source in the VBLGP J0923+4157 \citep{2026A&A...715L...3A} and showed from 44 local analogs \citep{2026arXiv261134144W} that 144\,MHz emission cannot cross a compact, ionized $10^{24}\,{\rm cm^{-2}}$ column, placing the radio plasma outside the dense gas or along low-column paths (\citealt{2026arXiv261137832A}; see also \citealt{2026arXiv261124387M} for a similar argument). Whether X-ray suppression tracks the optical Balmer diagnostics in a broader LLRD sample, whether radio output tracks that dense gas, and whether a compact spherical envelope can survive the parsec-scale radio outflows remain untested.

In this Letter, we combine X-ray, radio, and broad Balmer measurements for these 44 LLRDs to trace nuclear gas and outflows from the $10^{-5}$\,pc corona and $10^{-2}$\,pc broad-line region (BLR) out to $>1$\,pc radio plasma. On sub-parsec scales, X-ray weakness and Balmer diagnostics form a continuous sequence. On parsec scales, radio emission behaves non-monotonically, and its size, lifetime, and minimum energy constrain the gas covering geometry and accretion radiative efficiency in the X-ray-weak, radio-detected sources. We also outline a direct test of inclination versus envelope evolution with very long baseline interferometry (VLBI). We adopt $S_\nu\propto\nu^\alpha$ and a flat $\Lambda$CDM cosmology with $H_0=70\,{\rm km\,s^{-1}\,Mpc^{-1}}$ and $\Omega_{\rm m}=0.3$.

\section{Sample and measured quantities}
\label{sec:data}

The sample comprises the 44 LLRDs at $0.10\le z\le0.88$ compiled by \citet{2026arXiv261134144W} and \citet{2026arXiv261137832A}, adopting their bolometric luminosities $\Lbol$, black hole masses, and radio efficiencies $\Rbol\equiv\nu L_\nu(1.4\,{\rm GHz})/\Lbol$. Forced photometry in the LOFAR Two-metre Sky Survey (LoTSS) and the Very Large Array Sky Survey (VLASS), alongside targeted Very Large Array (VLA) data for J1047+0739 \citep{2026A&A...707L..17R}, yields eight radio detections. For the X-ray analysis, we use deep pointed observations from \epfxt{} and \chandra{} (Appendix~\ref{app:xray}). We adopt rest-frame 2--10\,keV apparent luminosities corrected for Galactic absorption and define $\Delta_X^{\rm app}=\log(\Lbol/\kX)-\log L_X^{\rm app}$ using the correction of \citet{2020A&A...636A..73D}. We classify sources with $\Delta_X^{\rm app}\ge0.5$\,dex (about $1.9\sigma$ given the 0.27\,dex scatter in $\log\kX$) as X-ray weak. A lower limit below this threshold leaves the classification open. Finally, we trace the optical features with the broad-line Balmer decrement (BD, the broad H$\alpha$/H$\beta$ flux ratio) and the Balmer break (BB, the ratio of the mean continuum $f_\nu$ just redward and blueward of the Balmer limit; Appendix~\ref{app:balmer}). Table~\ref{tab:master44} lists the derived quantities for all 44 sources.

\section{Results}
\label{sec:results}

\begin{figure}
\centering
\includegraphics[width=\columnwidth]{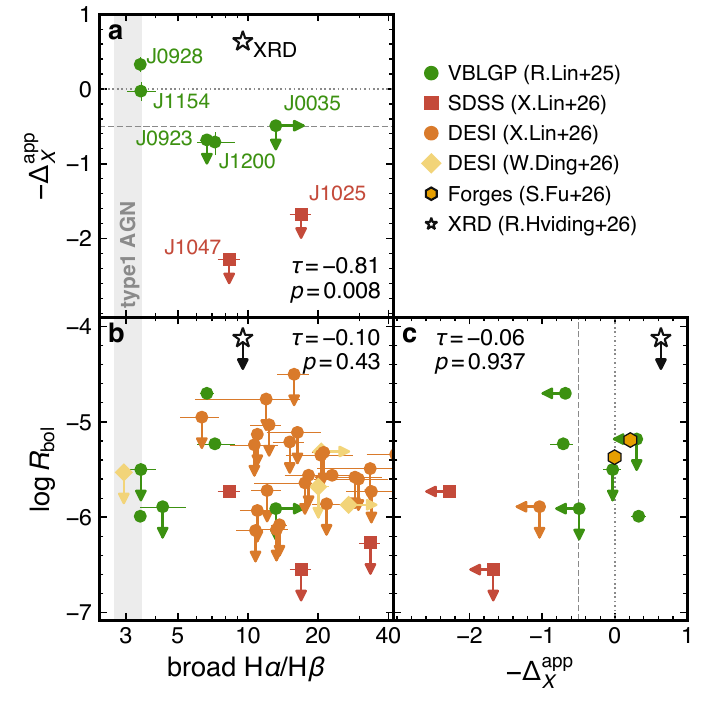}
\caption{Radio, optical, and X-ray properties of local LRD analogs. (a) Apparent X-ray output relative to expectation, $-\Delta_X^{\rm app}$, against the broad-line Balmer decrement, $\Hab$, for 7 LLRDs with deep X-ray data and BD measurements. (b) Radio efficiency, $\log\Rbol$, against the broad-line BD for 37 LLRDs with radio and BD data. (c) Radio efficiency against $-\Delta_X^{\rm app}$ for 9 LLRDs with deep X-ray and radio data. Colors identify the parent samples, and arrows indicate limits. The dotted and dashed lines mark $\Delta_X^{\rm app}=0$ and the X-ray-weak threshold of 0.5\,dex, respectively. The gray band shows the Balmer decrement range for unreddened type~1 AGN \citep{2008MNRAS.383..581D}. Generalized Kendall tests on the plotted variables give $(\tau,p)=(-0.81,0.008)$ in (a), $(-0.10,0.43)$ in (b), and $(-0.06,0.937)$ in (c). The high-redshift transitional LRDs XRD \citep{2026ApJ..1000L..18H} and Forges \citep{2026NatAs..10.1372F} are shown for comparison and excluded from these local-sample correlation tests. The Forges appear only in panel~(c) because they lack uniformly defined broad-line BDs (see Section~\ref{sec:results} and Appendix~\ref{app:stats}).}
\label{fig:three}
\end{figure}

\begin{figure}
\centering
\includegraphics[width=\columnwidth]{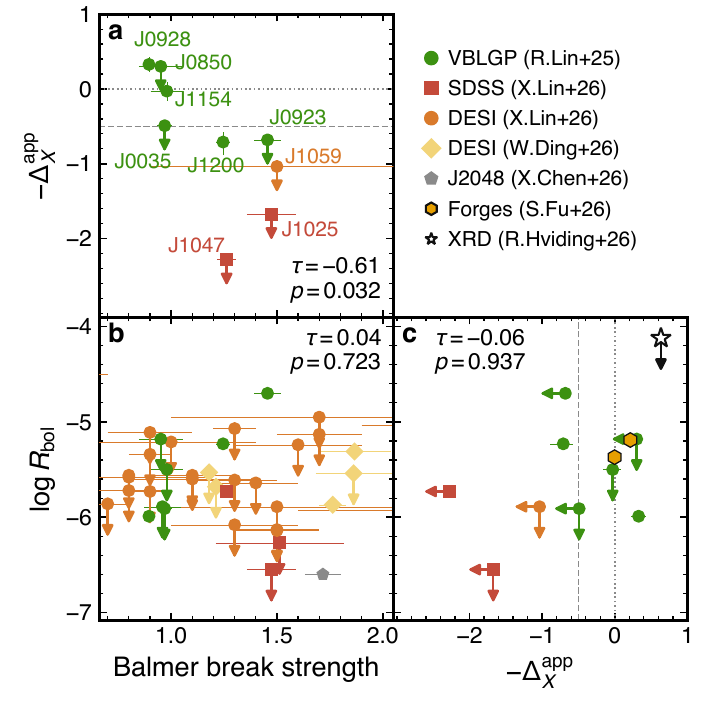}
\caption{As in Fig.~\ref{fig:three}, with Balmer break strength (BB) in place of the broad-line Balmer decrement. Panels (a) and (b) include 9 and 39 local sources, respectively. J2048$-$0024 appears only in panel~(b) because it lacks a pointed X-ray constraint, while XRD and Forges appear only in panel~(c).\label{fig:bb}}
\end{figure}

Across the seven LLRDs with pointed X-ray data and broad-line decrements, the X-ray deficit and the Balmer decrement define a single continuous sequence (Fig.~\ref{fig:three}a, Table~\ref{tab:master44}). J0928+2921 and J1154+0650 have $\Hab\approx3.5$, near the upper envelope of unreddened type~1 AGN \citep[mean $3.06$ with $0.03$\,dex scatter;][]{2008MNRAS.383..581D}, and show normal or excess X-ray output. The VBLGPs J0923+4157 and J1200+3312 have decrements near 7 and deficits of $>0.68$ and $0.71$\,dex, J0035+0848 has limits on both axes ($\Hab>13.16$ and $\Delta_X^{\rm app}>0.49$\,dex), while J1047+0739 and J1025+1402 have decrements of 8.3 and 16.9, He\,{\sc i} absorption, and X-ray deficits of $>2.28$ and $>1.67$\,dex. Because both are lower limits, the true deficit of J1025+1402 could equal or exceed that of J1047+0739. J1025+1402 also shows H$\alpha$ absorption \citep{2026ApJ...997..364L}. Evaluated with the generalized Kendall test for censored data \citep[][Appendix~\ref{app:stats}]{1986ApJ...306..490I}, the apparent X-ray output drops strongly with increasing decrement ($\tau=-0.81$ for BD versus $-\Delta_X^{\rm app}$, $p=0.008$). This trend is driven by a drop of at least 2.99\,dex in $L_X^{\rm app}$ across a narrow 0.82\,dex range in $\Lbol$, ruling out an artifact of $\Lbol$ estimation or X-ray depth, and turns the qualitative grouping within the VBLGPs \citep{2026ApJ..1012L...7C} into a continuous sequence across two parent samples. The Balmer break shows a similar trend. Among the nine LLRDs with deep pointed X-ray observations and BB measurements, stronger breaks are associated with larger apparent X-ray deficits ($\tau=-0.61$ for BB versus $-\Delta_X^{\rm app}$, $p=0.032$, Fig.~\ref{fig:bb}a). We restrict these tests to local analogs and show the high-redshift XRD and Forges as comparison objects. Appendix~\ref{app:stats} examines the effect of including the XRD in the BD--X-ray test.

In contrast to the optical--X-ray coupling, the radio efficiency shows no monotonic correlation with either the Balmer decrement ($\tau=-0.10$, $p=0.43$, Fig.~\ref{fig:three}b) or $-\Delta_X^{\rm app}$ ($\tau=-0.06$, $p=0.937$ for nine sources, Fig.~\ref{fig:three}c). Radio efficiency likewise shows no detectable monotonic correlation with BB among the 39 local analogs with usable measurements ($\tau=0.04$, $p=0.723$, Fig.~\ref{fig:bb}b). Radio detections are similarly frequent among individually classified X-ray-weak sources (three of five) and X-ray-normal sources (one of two). The moderately obscured, X-ray-weak J0923+4157 and J1200+3312 are the two most radio-efficient analogs ($\log\Rbol=-4.70$ and $-5.23$), compared with $-5.99$ for the X-ray-normal J0928+2921. Radio efficiency does not track the obscuring column monotonically. The heavily obscured, X-ray-weak J1051$-$0626 ($\mathrm{BD}>20.6$) follows within 0.08\,dex ($\log\Rbol=-5.31$), measured in VLASS with an optically thin steep spectrum ($\alpha=-1.09$) at Decl.~$-6.4^\circ$ outside the LoTSS survey footprint (Table~\ref{tab:radio}), and the extreme-decrement source J2146+1028 ($\mathrm{BD}>27$) is detected in LoTSS with $R_{\rm min}=1.12$\,pc, showing that parsec-scale, free--free transparent plasma coexists with the largest measured Balmer columns. Together with the free--free-suppressed compact core of J1047+0739 and the lower efficiencies of the clearing-stage sources, this partial decoupling of radio escape from the Balmer column naturally yields $\tau\approx0$ in monotonic rank tests (Sections~\ref{sec:channel} and~\ref{sec:test}). Their radio-to-X-ray ratios $\RX=\nu L_\nu(5\,{\rm GHz})/L_X^{\rm app}$ (with rest-frame 5\,GHz luminosities evaluated from power-law fits to the multi-band radio fluxes using the spectral indices in Table~\ref{tab:radio}) rise from $\log\RX=-4.85$ in J0928+2921, typical of radio-quiet AGN \citep{2008MNRAS.390..847L}, to $-2.99$ in J1200+3312 and $>-2.17$ in J1047+0739, exceeding the radio-loud threshold of $-4.5$ \citep{2003ApJ...583..145T} while $\Rbol$ spans only 1.3\,dex across the four radio detections among the seven local sources in Fig.~\ref{fig:three}a. Elevated $\RX$ therefore reflects X-ray suppression rather than boosted radio output.

Host star formation accounts for at most 3\%--15\% of the radio emission in the VBLGPs (Appendix~\ref{app:radio}). Although unresolved within the $6''$ ($\sim25$\,kpc) LoTSS beam, the rest-frame 190\,MHz emitters of J1200+3312 and J0923+4157 must exceed $R_{\rm min}=1.15$ and 1.17\,pc in radius (Table~\ref{tab:radio}) for an unboosted brightness temperature $T_{\rm b}\le10^{12}$\,K (\citealt{1969ApJ...155L..71K}; 3.6--3.7\,pc for $T_{\rm b}=10^{11}$\,K). Even this lower bound is a hundred times the BLR radius ($\sim 0.01$\,pc; \citealt{2013ApJ...767..149B}), and a thousand times the light-day scale of electron-scattering cocoons \citep{2026Natur.649..574R}. Because $T_{\rm b,rest}=\delta\,T_{\rm b,int}$ for a brightness-temperature-limited source of physical radius $R$ (so $R_{\rm min}\propto\delta^{-1/2}$), shrinking the emitter into the BLR would require an unphysical Doppler factor $\delta\sim10^4$ at 190\,MHz. The 190\,MHz plasma thus originates outside the compact dense gas that obscures the nucleus, consistent with free--free transparency along the radio sight line (Appendix~\ref{app:columns}).

For $T_{\rm b}=10^{12}$--$10^{11}$\,K ($R=1.15$--$3.7$\,pc), the minimum energy of a purely leptonic radio plasma and its magnetic field is $10^{51.1}$--$10^{51.9}$\,erg (Appendix~\ref{app:energy}). For full covering at $R_{\rm BLR}$, the dense gas has $0.25$--$2.5\,M_\odot$ in J1200+3312 and 1.7--17\,$M_\odot$ in J0923+4157, with binding energies of $10^{50.6}$--$10^{51.6}$ and $10^{50.0}$--$10^{51.0}$\,erg. The plasma energy is therefore comparable to or larger than the gas binding energy, and a sub-relativistic outflow at $0.1c$ powering this plasma carries a minimum mechanical momentum ($\sim10^{42.0}\,{\rm g\,cm\,s^{-1}}$ at $T_{\rm b}=10^{12}$\,K) already exceeding the lower end of the gas escape-momentum range ($10^{41.8}$--$10^{42.9}\,{\rm g\,cm\,s^{-1}}$; Table~\ref{tab:energy}). Larger emitter sizes ($E_{\rm min}\propto R^{9/7}$), sub-unity shock acceleration efficiency, protons in the plasma, or virial masses overestimated by electron scattering all strengthen this comparison.

\section{Discussion}
\label{sec:discuss}

\begin{figure*}
\centering
\includegraphics[width=\textwidth]{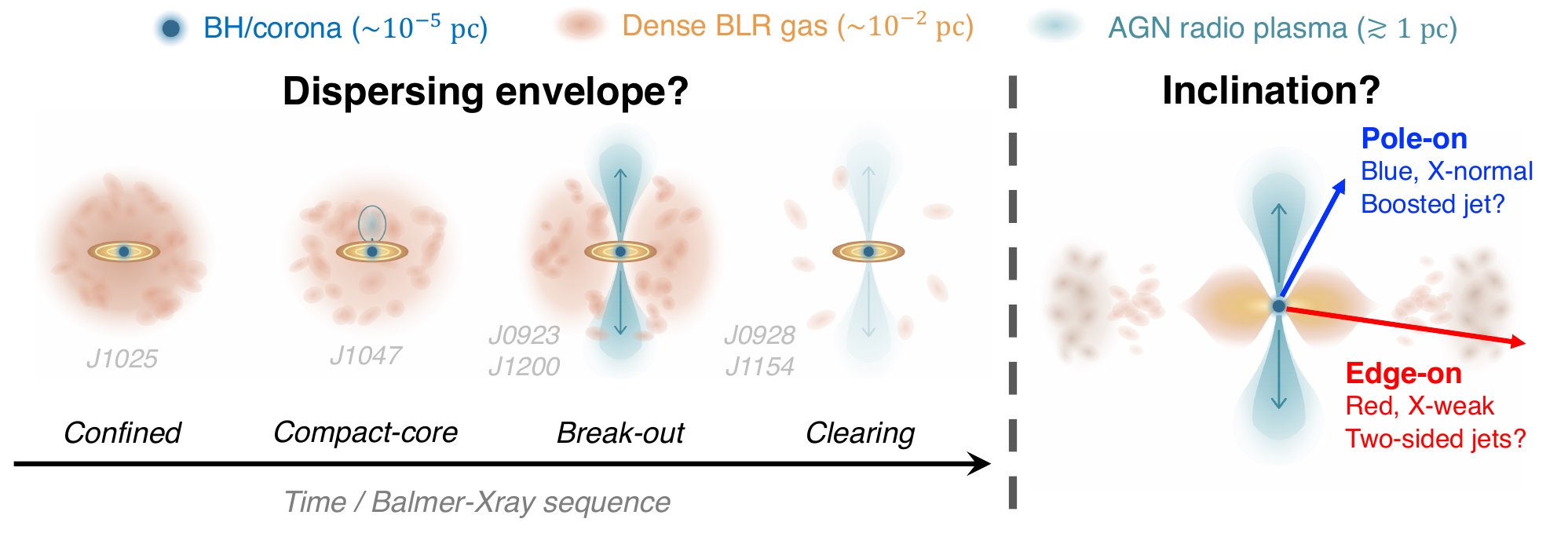}
\caption{Schematic obscuring and outflow geometries in local LRD analogs. Characteristic scales range from the X-ray corona ($\sim10^{-5}$\,pc) and dense BLR gas ($\sim0.01$\,pc) to the low-frequency radio emitters ($R_{\rm min}\gtrsim1$\,pc in J0923+4157 and J1200+3312). \textbf{Left.} Four stages of a proposed envelope-dispersal sequence, illustrated by sources with progressively smaller broad Balmer decrements. J1025+1402 illustrates the confined stage, with no radio or X-ray detection. J1047+0739 illustrates the compact-core stage, with a convex radio spectrum and $R_{\rm min}=0.004$\,pc at 7\,GHz. At breakout, the rest-frame 190\,MHz emission in J0923+4157 and J1200+3312 extends to radii of at least 1.15\,pc while the nuclei remain X-ray weak. J0928+2921 and J1154+0650 illustrate the clearing stage, with Balmer decrements similar to type~1 AGN and normal X-ray output. \textbf{Right.} In the inclination scenario, an equatorial view of a thick accretion flow yields stronger Balmer features and weaker X-rays, while a polar view can reveal a Doppler-boosted jet. If the jet is aligned with the inner flow, VLBI evidence for a near-axis view of J0923+4157 would disfavor a pure inclination explanation for its strong Balmer features and X-ray deficit.}
\label{fig:scales}
\end{figure*}

\subsection{Covering geometry versus accretion efficiency}
\label{sec:channel}

The X-rays follow one sight line from a $\sim10^{-5}$\,pc corona, the Balmer lines average over dense gas across $\sim0.01$\,pc, and the rest-frame $\sim190$\,MHz (observed 144\,MHz in LoTSS) emission probes scales of $\ge 0.6$--$2.4$\,pc (lower limits within the $\sim 25$\,kpc beam; Fig.~\ref{fig:scales}), spanning five orders of magnitude in radius. The link between X-ray weakness and both Balmer diagnostics (Figs.~\ref{fig:three}a and~\ref{fig:bb}a) supports obscuration of the corona by dense nuclear gas. The X-normal VBLGPs J0928+2921 and J1154+0650 have weak Balmer breaks and broad-line decrements near 3.5, while the X-weak VBLGPs have stronger breaks and larger decrements on average, with gas columns of $\NH\sim10^{22}$--$10^{24}\,{\rm cm^{-2}}$ inferred from the Balmer and X-ray diagnostics \citep{2026ApJ..1012L...7C}. For J1047+0739 and J1025+1402, which show large Balmer decrements and He\,{\sc i} or H$\alpha$ absorption \citep{2026ApJ...997..364L}, the X-ray deficits imply $\NH\gtrsim1.3\times10^{24}$ and $\gtrsim4.7\times10^{23}\,{\rm cm^{-2}}$, respectively, assuming normal intrinsic coronae (Appendix~\ref{app:columns}). The observed low-frequency radio emission comes from outside this gas and shows no monotonic trend with either measure, probing AGN-driven plasma beyond the obscuring envelope. The sample-mean radio efficiency of the local sample ($10^{-6.05}$ to $10^{-5.32}$, bracketing non-detections between zero and their upper limits; \citealt{2026arXiv261137832A}) is broadly comparable to the limit of $10^{-5.46}$ for $z\sim5$ broad-line AGN \citep{2026A&A...706A.372M}, so standard radio-quiet levels can explain current non-detections in high-redshift LRD stacks without anomalous jet suppression, though low-frequency absorption in compact phases (as in J1047+0739) can also suppress radio flux.

In the spherical envelope model of \citet{2025MNRAS.544.3407K}, dense gas chokes and reprocesses outflows only when its binding energy exceeds the energy injected over a dynamical time, below which the outflow unbinds the envelope. In J0923+4157 and J1200+3312, however, non-thermal AGN radio plasma already lies outside the dense gas ($R_{\rm min}\ge1.15$\,pc and free--free transparent; Section~\ref{sec:results}), storing minimum leptonic energy $E_{\rm min}/E_{\rm bind}\sim1.7\text{--}76$ in J0923+4157 ($0.6$--$27$ even if restricted to the 100--400\,MHz band; Appendix~\ref{app:energy}) and $0.3\text{--}14$ in J1200+3312 alongside a minimum mechanical momentum matching the gas escape momentum (Table~\ref{tab:energy}). Because momentum cannot be lost to radiative cooling, an isotropic outflow powering this plasma would have cleared a static shell at $R_{\rm BLR}$ once the injected mechanical power $P_{\rm out}$ matches $E_{\rm bind}/t_{\rm dyn}$ over a single dynamical time. In J0923+4157, this single-dynamical-time power bound is already met for shock acceleration efficiencies $\epsilon_e\le0.1$ at $T_{\rm b}=10^{12}$\,K and $k=0$, whereas at the high-column end of J1200+3312 ($\NH=10^{23}\,{\rm cm^{-2}}$) it requires either $\epsilon_e\lesssim0.01$ or heavy-particle loading $k\gtrsim37$ (such as $k=100$, which also drives the outflow momentum flux above shell gravity in both sources; Appendix~\ref{app:energy}). The timescales independently rule out a transient breakout without assuming equipartition or black hole masses. An outflow at $v=0.1c$ crosses $R_{\rm BLR}$ in $0.4$\,yr, whereas reaching $R_{\rm min}$ takes $\ge37\,(v/0.1c)^{-1}$\,yr, and J0923+4157 has persisted for $\ge23$\,yr in the rest frame with long-term brightening and a flat spectrum \citep{2026A&A...715L...3A}, arguing against a fading pre-envelope relic. Taken together, these sizes, lifetimes, energies, and momenta leave two viable interpretations for J0923+4157 and J1200+3312 (Appendix~\ref{app:energy}). Moving the dense gas to $10\,R_{\rm BLR}$ at fixed $\NH$ raises $E_{\rm bind}\propto R$, but $10\,R_{\rm BLR}\approx0.11$--$0.13$\,pc remains an order of magnitude smaller than $R_{\rm min}>1.15$\,pc (so it still cannot confine the parsec-scale free--free-transparent plasma) while raising the required replenishment rate $M_{\rm gas}/t_{\rm dyn}\propto R^{1/2}$ by another factor of 3.2. One viable geometry is non-spherical or patchy covering, leaving an escape path away from the X-ray sight line such as an inclined polar funnel \citep{2026A&A...714A.276M,2026ApJ..1010..232Z} or holes in a clumpy cocoon (Fig.~\ref{fig:scales}). Alternatively, a closed shell is continually rebuilt every dynamical time (1.4--6.3\,yr) at $0.18$--$2.7\,M_\odot\,{\rm yr^{-1}}$, which is 4--90 times the nominal $\eta=0.1$ accretion rate $\Lbol/(0.1c^2)$. The implied mass-supply regime differs between the two sources (Appendix~\ref{app:energy}). In J0923+4157 ($\lambda_{\rm Edd}=0.18$), the replenishment rate equals $(1.6$--$16)\,\dot{M}_{\rm Edd}$, consistent with photon-trapped, low-efficiency ($\eta\sim10^{-3}$--$0.01$) super-Eddington accretion \citep{2025MNRAS.544.3407K} if $\Lbol$ or $M_{\rm BH}$ carries a $\sim1$\,dex systematic offset. In J1200+3312 ($\lambda_{\rm Edd}=0.0075$), it is only $(0.03$--$0.31)\,\dot{M}_{\rm Edd}$, which remains sub-Eddington and cannot invoke photon trapping unless nominal $\Lbol$ or $M_{\rm BH}$ is revised by 1--2\,dex, or unless the shell is fed by a local circulating or fountain flow at $R_{\rm BLR}$ decoupled from $\eta$. The high-redshift XRD \citep{2026ApJ..1000L..18H} points to the same non-spherical or patchy geometry. Its large broad Balmer decrement ($\mathrm{BD}=9.5$) alongside an X-ray excess ($-\Delta_X^{\rm app}=+0.635$; Fig.~\ref{fig:three}a) is hard to accommodate in a uniform spherical shell, but follows naturally if the narrow sight line to the $10^{-5}$\,pc corona clears before the surrounding $10^{-2}$\,pc BLR gas disperses (Appendix~\ref{app:stats}). By contrast, the radio-undetected majority of local analogs (36 of 44, including J1025+1402) in the survey data, compact sub-BLR radio cores such as J1047+0739, and radio-silent high-redshift LRDs remain consistent with an envelope-confined or outflow-quiet phase in which the gas binding energy still exceeds any injected mechanical energy.

\subsection{Orientation effect or envelope evolution?}
\label{sec:test}

Ordered by obscuring gas column (Fig.~\ref{fig:scales}), the local LRD analogs span from absorbed, radio/X-ray-undetected systems (J1025+1402) and a peaked-spectrum, sub-parsec core with $\Delta_X^{\rm app}>2.28$\,dex (J1047+0739, whose inverted low-frequency spectrum implies compactness with $R_{\rm min}=0.004$\,pc at 7\,GHz; \citealt{2026A&A...707L..17R}; \citealt{2026arXiv261137832A}), through moderately obscured parsec-scale emitters (J1200+3312 and J0923+4157, with $R_{\rm min}>1$\,pc), to the X-ray-normal VBLGPs J0928+2921 and J1154+0650, both with broad Balmer decrements near 3.5. In envelope-dispersal models \citep[e.g.,][]{2025MNRAS.544.3407K,2026ApJ..1000L..18H}, this sequence reflects a radio source expanding from a compact absorbed core to parsec scales as the gas clears, predicting larger sizes and lower turnover frequencies toward the X-ray-normal end of the X-ray--Balmer sequence. In this picture, low-frequency radio output rises and then fades along the sequence. It is suppressed by free--free absorption in the compact, high-column phase (J1025+1402, J1047+0739), brightens once the expanding plasma becomes free--free transparent on parsec scales at intermediate columns (J1200+3312, J0923+4157), and fades through adiabatic expansion after the confining gas disperses (J0928+2921, J1154+0650). Such non-monotonic behavior naturally gives $\tau\approx0$ in monotonic rank tests (Section~\ref{sec:results}), though existing survey upper limits across the 44 sources do not yet establish the significance of a peak. Because the jet orientation is decoupled from a quasi-spherical or patchy envelope, a beamed jet can still appear at high gas column. Inclination models \citep{2026A&A...714A.276M,2026ApJ..1010..232Z} place the strongest Balmer signatures and X-ray deficits along equatorial sight lines. If the jet and inner flow axis are aligned, a near-axis observer should see less obscuration.

J0923+4157 offers a direct test of this geometric prediction. Its Balmer diagnostics (a large break and a broad-line decrement of 6.7), blackbody-like optical continuum, and apparent X-ray deficit of $\Delta_X^{\rm app}>0.68$\,dex together suggest a large gas column, $\NH\sim10^{23}$--$10^{24}\,{\rm cm^{-2}}$ \citep{2026ApJ..1012L...7C}. In a pure inclination scenario, these features favor a viewing angle closer to the disk plane. Yet alongside its parsec-scale radio emission, it displays a flat radio spectrum ($\alpha=-0.30\pm0.11$) and multi-year gigahertz variability characteristic of a compact, possibly beamed core \citep{2026A&A...715L...3A}. By contrast, the unreddened, X-ray-strong J0928+2921, expected to lie closer to pole-on under pure inclination, shows a steep spectrum ($\alpha=-0.59$) and an order-of-magnitude lower radio efficiency. If VLBI detects apparent superluminal motion, a variability brightness temperature of the VLBI-confirmed core exceeding the equipartition limit ($\sim 5\times10^{10}$\,K), or a strongly one-sided core--jet structure whose missing counterjet is ruled out as free--free absorption in multifrequency spectral-index maps, then J0923+4157 is viewed close to the jet axis. Provided the jet is aligned with the inner accretion flow, this would disfavor a pure inclination explanation. A symmetric, two-sided morphology remains compatible with both pictures.

Future X-ray observations can complement the radio tests. Deeper hard X-ray observations of J1047+0739 and J1025+1402 could tighten the constraints on their absorbing columns for an assumed normal intrinsic corona, building on the NuSTAR upper limit for J1025+1402 \citep{2026MNRAS.545f2235J}. For J1200+3312, repeat observations could establish whether the tentative factor-of-5.3 flux difference between eRASS:3 and \epfxt{} ($1.9\sigma$, Appendix~\ref{app:xray}) reflects genuine variability or Eddington bias. Spectra taken at different flux levels could then test whether changes in the absorbing column account for the variability. Finally, deeper pointed observations of DESI analogs with measured Balmer properties would extend the optical--X-ray test to a much larger sample.

\section{Conclusions}
\label{sec:summary}

Combining X-ray, broad Balmer, and low-frequency radio observations of 44 local LRD analogs traces nuclear gas and outflows from $10^{-5}$\,pc to $>1$\,pc. On sub-parsec scales, the apparent X-ray deficit increases steadily with both the broad-line Balmer decrement and the Balmer break. On parsec scales, radio efficiency shows no monotonic trend with either Balmer measure or X-ray weakness. While J0923+4157 and J1200+3312 are the most radio-efficient detections, parsec-scale and optically thin steep-spectrum emission also occurs at the highest Balmer decrements (J2146+1028 and J1051$-$0626), reflecting partial decoupling of radio escape from the nuclear column alongside compact free--free absorption, parsec-scale breakout, and fading. In J0923+4157 and J1200+3312, the $>1$\,pc minimum sizes, multi-decade persistence, and minimum leptonic energies require either non-spherical or patchy gas covering (leaving an escape path away from the X-ray sight line, as also suggested by the X-ray-bright, high-decrement XRD), or continual rebuilding of a closed shell on dynamical timescales. The latter corresponds to low-efficiency ($\eta\sim10^{-3}$--$0.01$) super-Eddington mass supply in J0923+4157 (requiring a $\sim1$\,dex offset in nominal $\Lbol$ or $M_{\rm BH}$), and to either circulating fountain flows or 1--2\,dex systematic revisions to nominal $\Lbol$ or $M_{\rm BH}$ in sub-Eddington J1200+3312. The radio-undetected majority and compact sub-BLR cores remain compatible with envelope confinement. Finally, for a jet aligned with the inner accretion flow, VLBI evidence of a Doppler-boosted, near-axis core--jet structure in J0923+4157 (with free--free absorption ruled out by multifrequency imaging) would disfavor pure inclination.

\begin{acknowledgments}
This work was supported by the Strategic Priority Research Program (Category B) of the Chinese Academy of Sciences.
This work uses data from \epfxt{}, \erosita{}, the \chandra{} Source Catalog, LoTSS, VLASS, ASKAP, FIRST, NVSS, VLA-COSMOS, VizieR, and HEASARC. SJC is grateful to Zeyu Chen for helpful comments and for assistance with the schematic in Fig.~\ref{fig:scales}. 
\end{acknowledgments}

\clearpage
\restartappendixnumbering
\appendix
\makeatletter\@two@colfalse\makeatother
\onecolumngrid

\section{X-ray data and expected X-ray output}

\subsection{Pointed and survey X-ray data}
\label{app:xray}

We collect deep pointed observations from \epfxt{} and the \chandra{} archive. \epfxt{} observed six of the seven VBLGPs identified by \citet{2025ApJ...980L..34L} (excluding J1222+3602 because a bright AGN $20''$ away contaminates the \epfxt{} aperture; \citealt{2026ApJ..1012L...7C}) with module-averaged exposures of 3.4--15.7\,ks. We use archival \chandra{} observations of J1025+1402 and J1047+0739 \citep{2026ApJ...997..364L} and of J1059+3149 (ObsID 14966). This gives pointed observations of nine sources (six VBLGPs and three \chandra{} targets; Table~\ref{tab:bolcorr}).

To measure the rest-frame 2--10\,keV apparent luminosity, we fit the observed 0.5--8\,keV counts with a power law of fixed photon index $\Gamma=1.8$ and Galactic absorption. After removing Galactic absorption, we integrate the model over the rest-frame 2--10\,keV band. The spectra of the two \epfxt{} sources classified as X-ray normal by \citet{2026ApJ..1012L...7C}, J0928+2921 and J1154+0650, favor models with additional absorption. For J0928+2921 we adopt the partial-covering model ($\NH=9.0\times10^{22}\,{\rm cm^{-2}}$, covering fraction 0.935, $\Gamma=2.13$; \citealt{2026ApJ..1012L...7C}) and exclude host emission. For J1154+0650 we fit a fully covering absorber ($\NH=3.5\times10^{22}\,{\rm cm^{-2}}$, $\Gamma=1.8$). We retain source absorption when integrating both models, obtaining $\log(L_X^{\rm app}/{\rm erg\,s^{-1}})=43.87^{+0.10}_{-0.10}$ and $43.37^{+0.12}_{-0.13}$, respectively. These luminosities differ slightly from those reported by \citet{2026ApJ..1012L...7C} because our values retain the attenuation at the source. For the remaining seven sources we report six upper limits and one low-significance \epfxt{} detection (J1200+3312). Using Xstack \citep{2025A&A...701A.144C}, \citet{2026ApJ..1012L...7C} found that three X-weak VBLGPs have a mean intrinsic X-ray output $\sim$0.5--0.7\,dex below that expected from unobscured type~1 AGN relations (about 0.6--0.8\,dex using luminosities derived from the source-attenuated power law).

Twelve additional sources have X-ray constraints from the \erosita{} all-sky survey (eRASS:3) \citep{2026A&A...712A.171R,2024A&A...682A..35T}. We use the observed 0.2--2.3\,keV catalog flux or its $3\sigma$ upper limit, $F_{\rm soft}$. Using the \erosita{} response to rescale the survey conversion from $\Gamma=2$ to 1.8 at fixed $N_{\rm H,Gal}=3\times10^{20}\,{\rm cm^{-2}}$, we obtain a Galactic-absorption-corrected 2--10\,keV flux of $1.206\,F_{\rm soft}$. The corresponding rest-frame luminosity is $L_X^{\rm app}=4\pi D_L^2(1.206\,F_{\rm soft})(1+z)^{-0.2}$ (Table~\ref{tab:master44}). The survey data are generally too shallow to classify these sources by X-ray weakness (ten of twelve remain unclassified). Of the two survey-classified sources, J1051$-$0626 ($\mathrm{BD}>20.6$, $\mathrm{BB}=1.87$, $\Delta_X^{\rm app}>0.64$, radio-detected) follows the X-ray--Balmer sequence and radio decoupling. The other, J0852$-$0411 ($\mathrm{BD}=2.93$, $\mathrm{BB}=1.18$, eRASS:3 detection with $\Delta_X^{\rm app}=0.52$), sits just 0.02\,dex above our 0.5\,dex X-ray-weak threshold (within $2\sigma$ of the 0.27\,dex scatter in $\log\kX$). For J0852$-$0411, we estimate the apparent rest-frame 2--10\,keV luminosity from the observed 0.2--2.3\,keV flux assuming $\Gamma=1.8$ and Galactic absorption alone. If absorption at the source preferentially suppresses the soft flux, this conversion could underestimate the apparent hard-band luminosity and thus overestimate the X-ray deficit. We therefore use only pointed \epfxt{} and \chandra{} observations in the X-ray correlation analysis. Deeper observations could establish where these additional sources fall on the optical--X-ray relation.

For sources observed by both instruments, we compare the \epfxt{} measurements with the eRASS:3 catalog values, using the fitted \epfxt{} models to express both in the observed 0.2--2.3\,keV band. For J0928+2921 the adopted partial-covering AGN model predicts an attenuated log luminosity of 43.27 in the observed 0.2--2.3\,keV band, consistent with the eRASS:3 catalog flux expressed as $\log(4\pi D_L^2 F_{0.2\text{--}2.3})=43.15^{+0.12}_{-0.17}$. For J1154+0650 the prediction of 42.46 lies below the survey upper limit of 43.15. For J1200+3312 the \epfxt{} observations on 2026 May 3--10 give a model-derived 0.2--2.3\,keV flux of $6.1\times10^{-15}\,{\rm erg\,cm^{-2}\,s^{-1}}$, a factor of 5.3 below the eRASS:3 flux (first three surveys, 2019 December--2021 June) of $(3.3\pm1.4)\times10^{-14}\,{\rm erg\,cm^{-2}\,s^{-1}}$. The difference is tentative ($1.9\sigma$), and the eRASS:3 detection lies close to the catalog threshold.

\subsection{Expected X-ray output}
\label{app:bolcorr}

Table~\ref{tab:bolcorr} lists the X-ray deficit $\Delta_X^{\rm app}\equiv\log(L_{X,\rm exp}/L_X^{\rm app})$ for five estimates of the expected X-ray output $L_{X,{\rm exp}}$. These are the piecewise bolometric correction of \citet{2026arXiv261137832A} ($k_{\rm bol}=20$, 50, and 100 for $\log\Lbol<44.5$, 44.5--45.5, and $\ge45.5$), the general $\kX(\Lbol)$, type~1, and $\kX(\lambda_{\rm Edd})$ relations of \citet{2020A&A...636A..73D}, and the 2\,keV luminosity deficit relative to the optical-to-X-ray slope $\alpha_{\rm ox,exp}(L_{\nu,2500\,\text{\AA}})$ of \citet{2007ApJ...665.1004J}, which does not rely on $\Lbol$. The general relation of \citet{2020A&A...636A..73D}, $\kX=a[1+(\log(\Lbol/L_\odot)/b)^c]$ with $a=10.96$, $b=11.93$, and $c=17.79$ (scatter 0.27\,dex), is adopted in the main text because it applies uniformly to both type~1 and type~2 AGN at a given luminosity and avoids the artificial 0.4\,dex step of the piecewise prescription at $\log\Lbol=44.5$. The alternative prescriptions illustrate the systematic uncertainty in the expected luminosity. For J1200+3312 the deficit ranges from 0.45 to 0.82\,dex across the five estimates.

\def\localTableNotes{A26b denotes the piecewise correction of \citet{2026arXiv261137832A}. D20 denotes the general, type~1, and Eddington-ratio corrections of \citet{2020A&A...636A..73D}. We define $\alpha_{\rm ox}^{\rm app}=0.3838\log(L_{\nu,\mathrm{2\,keV}}^{\rm app}/L_{\nu,2500\,\text{\AA}})$ and $\Delta\alpha_{\rm ox}^{\rm app}=\alpha_{\rm ox}^{\rm app}-\alpha_{\rm ox,exp}$. The monochromatic deficit is $\log(L_{\nu,\mathrm{2\,keV,exp}}/L_{\nu,\mathrm{2\,keV}}^{\rm app})=-\Delta\alpha_{\rm ox}^{\rm app}/0.3838$ for the relation of \citet{2007ApJ...665.1004J}. The 68\% measurement errors shown under D20 apply to all four broadband deficits at fixed expected luminosity. Monochromatic errors include the X-ray and UV measurement uncertainties. Neither interval includes intrinsic relation scatter. Checkmarks indicate radio detections.}
\begin{deluxetable}{lcccccc}
\tabletypesize{\scriptsize}
\setlength{\tabcolsep}{2pt}
\tablewidth{0pt}
\tablecaption{Apparent X-ray deficits for the nine local sources with adopted \epfxt{} or \chandra{} measurements or limits.\label{tab:bolcorr}}
\tablehead{Source & A26b & D20 & D20 t1 & D20 $\lambda_{\rm Edd}$ & $\Delta\log L_{\nu,\mathrm{2\,keV}}^{\rm app}$ & radio }
\startdata
J0035+0848 & $>0.27$ & $>0.49$ & $>0.44$ & $>0.30$ & $>0.54$ & $\times$ \\
J0850+3030 & $>-0.55$ & $>-0.30$ & $>-0.36$ & $>-0.53$ & $>0.39$ & $\times$ \\
J0923+4157 & $>0.47$ & $>0.68$ & $>0.63$ & $>0.39$ & $>0.55$ & $\checkmark$ \\
J0928+2921 & $-0.88$ & $-0.33\pm0.10$ & $-0.36$ & $-0.40$ & $-0.07_{-0.11}^{+0.12}$ & $\checkmark$ \\
J1025+1402 & $>1.44$ & $>1.67$ & $>1.62$ & $>1.37$ & $>1.30$ & $\times$ \\
J1047+0739 & $>2.08$ & $>2.28$ & $>2.23$ & $>1.94$ & $>1.98$ & $\checkmark$ \\
J1059+3149 & $>0.47$ & $>1.04$ & $>1.00$ & \ldots & $>0.64$ & $\times$ \\
J1154+0650 & $-0.55$ & $0.03_{-0.12}^{+0.13}$ & $-0.01$ & $-0.05$ & $0.21_{-0.09}^{+0.12}$ & $\times$ \\
J1200+3312 & $0.52$ & $0.71_{-0.14}^{+0.18}$ & $0.67$ & $0.82$ & $0.45_{-0.14}^{+0.18}$ & $\checkmark$ \\
\enddata
\tablecomments{\localTableNotes}
\end{deluxetable}

\section{Balmer measurements and statistical tests}

\subsection{Balmer break and broad-line decrement}
\label{app:balmer}
We measure the Balmer break as the ratio of the mean continuum $f_\nu$ in the rest-frame 4000--4100 and 3620--3720\,\AA{} windows (red over blue), following the definition used by \citet{2026ApJ..1012...75L}. For their 27 DESI sources we adopt the published values and uncertainties from Table~1. For the other 17 sources we measure BB from the total spectrum after correcting for Galactic extinction at observed wavelengths, propagating independent pixel errors. The wider windows used by \citet{2026ApJ..1012L...7C} give broadly similar break strengths for the VBLGPs. Table~\ref{tab:master44} retains all 44 values. For correlations involving BB we require sufficient blue-band spectral quality ($\mathrm{S/N}\ge3$), excluding J1620+3148, J1641+0708, J1909+5831, and J2255+1542.

For the broad Balmer decrement (BD, defined as $F_{\mathrm{H}\alpha,\mathrm{b}}/F_{\mathrm{H}\beta,\mathrm{b}}$), we adopt published measurements where available. For five VBLGPs we use \citet{2026ApJ..1012L...7C}, and for three SDSS sources we use \citet{2026ApJ...997..364L}. For the DESI sample of \citet{2026ApJ..1012...75L} we divide the broad-line luminosities in their Table~B.1, excluding narrow and separately tabulated outflow components. For sources without a published BD we use our own broad-line fits where reliable (Table~\ref{tab:master44}). We obtain 38 BD constraints, including three lower limits. Of the six sources without BD, both J0850+3030 and J2357$-$1128 lack secure broad H$\alpha$ detection. For J1017+3114, J1059+3149, and J1642+0426, H$\alpha$ lies beyond the red end of the available DESI spectrum. For J2048$-$0024, \citet{2026ApJ...999...30C} report broad H$\alpha$ but they give no quantitative upper limit on broad H$\beta$. Because J0716+5433 lacks $\Lbol$ and $\Rbol$ measurements (Table~\ref{tab:master44}), the local radio-correlation samples contain 37 sources for BD and 39 sources for BB.

\subsection{Statistical tests of the X-ray, Balmer, and radio relations}
\label{app:stats}

For the X-ray--Balmer relations in the main text, we use local LRDs with deep pointed \epfxt{} or \chandra{} observations, comprising seven with BD constraints and nine with BB measurements. The strong anticorrelation between BD and $-\Delta_X^{\rm app}$ persists after excluding J0035+0848, the only source with limits on both axes ($\tau=-0.86$, $p=0.022$; Table~\ref{tab:stats}). Testing BD directly against the observed $\log L_X^{\rm app}$ (without invoking $\Lbol$ or $\kX$) yields $\tau=-0.75$ and exact $p=0.029$ across the seven sources, confirming that the trend is not an artifact of bolometric corrections or extinction-coupled $\Lbol$ estimates. Restricting the sample to the VBLGPs alone preserves the negative correlation ($\tau=-0.84$ for BD across five sources and $\tau=-0.55$ for BB across six sources), but the smaller sample size reduces the formal significance ($p=0.100$ and $0.250$, respectively; Table~\ref{tab:stats}), showing that the statistical significance relies on combining the VBLGPs with the high-BD SDSS LRD analogs (J1025+1402 and J1047+0739). Adding the high-redshift XRD weakens the relation ($\tau=-0.43$, $p=0.185$). At fixed optical luminosity, current X-ray flux limits favor the detection of X-ray-bright LRDs at high redshift, so objects like the XRD may be overrepresented among individual detections. Its large decrement and apparent X-ray excess \citep{2026ApJ..1000L..18H} are hard to fit into a uniform spherical shell, but arise naturally in a patchy or polar-channel geometry where the compact $10^{-5}$\,pc corona is viewed through a clearer sight line than the bulk $10^{-2}$\,pc BLR (Section~\ref{sec:channel}), or if X-ray beaming enhances the observed coronal flux. For BB, restricting the test to the same seven sources used for BD preserves the sign and magnitude of the correlation ($\tau=-0.67$ versus $-0.61$ for all nine), although the two-sided probability increases from 0.032 to 0.063.

Radio efficiency shows no significant correlation with BD or BB in the local samples with both quantities available (37 and 39 sources, respectively, after excluding J0716+5433 which lacks $\Rbol$). The same holds when each test is restricted to its corresponding pointed X-ray sample. Radio efficiency also shows no significant correlation with $-\Delta_X^{\rm app}$ in either the nine-source pointed sample or the seven sources with BD constraints.

\def\localTableNotes{We use the generalized Kendall statistic for censored data \citep{1986ApJ...306..490I}, normalized as $\tau=\sum a_{ik}b_{ik}/\sqrt{(\sum a_{ik}^2)(\sum b_{ik}^2)}$ to account for censored-pair ties. Two-sided $p$ values come from permuting values together with their limit flags, using all permutations for $n\leq9$ and 20,000 permutations otherwise. Unless otherwise noted, X-ray tests use $-\Delta_X^{\rm app}$, as plotted. Pointed (BD) and Pointed (BB) denote the seven and nine local sources in panel (a) of Figs.~\ref{fig:three} and~\ref{fig:bb}, respectively, and VBLGP only denotes the pointed \epfxt{} VBLGP subsample from \citet{2025ApJ...980L..34L}. The XRD is included only in the row labeled \emph{With XRD}, using BD $=9.5$ from \citet{2026ApJ..1000L..18H} and our \chandra{} fit ($-\Delta_X^{\rm app}=+0.635$).}
\begin{deluxetable}{llccc}
\tabletypesize{\scriptsize}
\setlength{\tabcolsep}{2pt}
\tablewidth{0pt}
\tablecaption{Statistical correlation tests and subsample robustness.\label{tab:stats}}
\tablehead{Variables & Sample & $n$ & $\tau$ & $p$ }
\startdata
BD, $-\Delta_X^{\rm app}$ & Pointed (BD) & 7 & $-0.81$ & 0.008 \\
 & Without J0035 & 6 & $-0.86$ & 0.022 \\
 & VBLGP only & 5 & $-0.84$ & 0.100 \\
 & With XRD & 8 & $-0.43$ & 0.185 \\
\noalign{\smallskip}
BD, $\log L_X^{\rm app}$ & Pointed (BD) & 7 & $-0.75$ & 0.029 \\
\noalign{\smallskip}
BB, $-\Delta_X^{\rm app}$ & Pointed (BB) & 9 & $-0.61$ & 0.032 \\
 & Pointed (BD) & 7 & $-0.67$ & 0.063 \\
 & VBLGP only & 6 & $-0.55$ & 0.250 \\
\noalign{\smallskip}
BD, $\log\Rbol$ & Local & 37 & $-0.10$ & 0.43 \\
 & Pointed (BD) & 7 & $-0.29$ & 0.433 \\
\noalign{\smallskip}
BB, $\log\Rbol$ & Local & 39 & $0.04$ & 0.723 \\
 & Pointed (BB) & 9 & $0.11$ & 0.794 \\
\noalign{\smallskip}
$-\Delta_X^{\rm app}$, $\log\Rbol$ & Pointed (BB) & 9 & $-0.06$ & 0.937 \\
 & Pointed (BD) & 7 & $-0.14$ & 0.799 \\
\enddata
\tablecomments{\localTableNotes}
\end{deluxetable}

\section{Origin of the radio emission and obscuring columns}

\subsection{Origin of the radio emission}
\label{app:radio}

The minimum radius $R_{\rm min}$ of a synchrotron radio emitter of brightness temperature $T_{\rm b}$ is derived from $L_\nu=8\pi^2k_{\rm B}T_{\rm b}\nu^2R^2/c^2$ (integrating the isotropic emergent flux $\pi I_\nu$ over the spherical surface area $4\pi R^2$) evaluated at the lowest rest frequency where the source is detected (Table~\ref{tab:radio}), assuming spherical geometry. Adopting the theoretical inverse Compton limit $T_{\rm b}\le10^{12}$\,K \citep{1969ApJ...155L..71K} yields strict conservative lower bounds on the physical sizes of the rest-frame 190\,MHz emitters ($R_{\rm min}=0.61$--$2.40$\,pc for the five LoTSS detections, and $0.61$--$1.17$\,pc for the three VBLGPs; Tables~\ref{tab:radio} and~\ref{tab:energy}), which expand to $R_{\rm min}\approx1.9$--$7.6$\,pc ($1.9$--$3.7$\,pc for the three VBLGPs) for an equipartition brightness temperature of $10^{11}$\,K. In contrast, if the 190\,MHz emission were thermal free--free radiation at $T_e=10^4$\,K, the required emitter radii would be $R_{\rm th}=6$--$24$\,kpc ($6.1$--$11.7$\,kpc for the three VBLGPs; Table~\ref{tab:radio}), orders of magnitude larger than the compact host galaxies ($R_e\lesssim1$\,kpc), which rules out a thermal origin.

Host star-formation rates (SFRs) are estimated from narrow H$\alpha$ emission lines corrected for host galaxy dust extinction using the narrow-line Balmer decrements \citep{1989ApJ...345..245C,2012ARA&A..50..531K,2026ApJ..1012L...7C}. Comparing these host SFRs with the radio-equivalent star-formation rates derived from the 1.4\,GHz calibration of \citet{2011ApJ...737...67M} demonstrates that host star formation accounts for at most 15\%, 6\%, and 3\% of the total radio emission in J0928+2921, J1200+3312, and J0923+4157, respectively. Because narrow H$\alpha$ can be partially excited by the central AGN, these fractions represent strict upper bounds, confirming that the observed radio emission is dominated by nuclear non-thermal AGN synchrotron radiation. For J1047+0739, the VLA detection at 6\,GHz reveals an unresolved core ($<0.07''$, $<200$\,pc) with an inverted spectrum at lower frequencies turning over to a steep spectrum ($\alpha=-0.89$) above gigahertz frequencies \citep{2026A&A...707L..17R,2026arXiv261137832A}, characteristic of a compact absorbed core ($R_{\rm min}=0.004$\,pc). For J2048$-$0024, J2146+1028, J1717+3807, and J1051$-$0626, host SFRs from optical narrow lines are unavailable, and J2048$-$0024 is known to host an intense starburst of several hundred $M_\odot\,{\rm yr^{-1}}$ \citep{2026ApJ...999...30C}. Because host star formation contributes at most 3\%--15\% of the radio output in the key sources ($\le0.07$\,dex in $\log\Rbol$), subtracting it does not alter source rankings or the lack of correlation with dense gas, justifying the direct use of observed $\Rbol$ in Section~\ref{sec:results}.

\def\localTableNotes{$\nu_{\rm rest}$ is the lowest rest frequency with a $\ge3\sigma$ detection. $R_{\rm min}$ is the minimum radius for $T_{\rm b}=10^{12}$ and $10^{11}$\,K, and $R_{\rm th}$ that for thermal emission at $10^4$\,K. ${\rm SFR}_{\rm radio}$ is computed from the rest-frame 1.4\,GHz luminosity scaled from $\nu_{\rm rest}$ using the fitted multi-band spectral index $\alpha$ (matching the multi-band SED basis of $\RX$ in Section~\ref{sec:results}, whereas $\Rbol$ in Table~\ref{tab:master44} adopts the homogenized $\alpha=-0.7$ values of \citealt{2026arXiv261134144W} and \citealt{2026arXiv261137832A}). ${\rm SFR}_{{\rm H}\alpha}$ is the dust-corrected host value from narrow H$\alpha$ \citep{2026ApJ..1012L...7C}. For J1047+0739, $\alpha$ is measured in the optically thin regime above the gigahertz turnover \citep{2026A&A...707L..17R}.}
\begin{deluxetable}{lcccccccc}
\tabletypesize{\scriptsize}
\setlength{\tabcolsep}{2pt}
\tablewidth{0pt}
\tablecaption{Sizes and star-formation rates of the radio-detected sources.\label{tab:radio}}
\tablehead{Source & Band & $\nu_{\rm rest}$ & $\alpha$ & \multicolumn{2}{c}{$R_{\rm min}$ (pc)} & $R_{\rm th}$ & ${\rm SFR}_{\rm radio}$ & ${\rm SFR}_{{\rm H}\alpha}$ \\
 & & (GHz) & & $10^{12}$\,K & $10^{11}$\,K & (kpc) & \multicolumn{2}{c}{($M_\odot\,{\rm yr^{-1}}$)} }
\startdata
J0923+4157 & LoTSS & 0.19 & $-$0.30 & 1.17 & 3.71 & 11.7 & 202 & 6.1 \\
J1200+3312 & LoTSS & 0.19 & $-$0.60 & 1.15 & 3.62 & 11.5 & 101 & 6.2 \\
J0928+2921 & LoTSS & 0.19 & $-$0.59 & 0.61 & 1.92 & 6.1 & 28 & 4.2 \\
J2146+1028 & LoTSS & 0.18 & $-$0.42 & 1.12 & 3.55 & 11.2 & 126 & \ldots \\
J2048$-$0024 & LoTSS & 0.21 & $-$0.41 & 2.40 & 7.58 & 24.0 & 826 & \ldots \\
J1717+3807 & VLASS & 3.59 & 0.01 & 0.013 & 0.043 & 0.13 & 17 & \ldots \\
J1051$-$0626 & VLASS & 4.14 & $-$1.09 & 0.038 & 0.12 & 0.38 & 590 & \ldots \\
J1047+0739 & VLA & 7.01 & $-$0.89 & 0.004 & 0.012 & 0.04 & 21 & \ldots \\
\enddata
\tablecomments{\localTableNotes}
\end{deluxetable}

\subsection{Columns along the radio and X-ray paths}
\label{app:columns}

Free--free absorption at rest frequency $\nu$ in front of a radio emitter reaches $\tff=1$ for an electron column \citep[][Eq.~1]{2026arXiv261137832A}
\begin{equation}
\begin{aligned}\NeFFA & =1.7\times10^{22}\,\left(\frac{\nu}{3\,{\rm GHz}}\right)^{1.05}\left(\frac{\Delta R}{1\,{\rm pc}}\right)^{0.5} \\ &\quad\times\left(\frac{T_e}{10^4\,{\rm K}}\right)^{0.675}f_V^{0.5}\,{\rm cm^{-2}},
\end{aligned}
\label{eq:ne}
\end{equation}
where $\Delta R$ is the path length, $T_e$ the electron temperature, and $f_V\le1$ the volume filling factor. For the LoTSS detections at rest-frame 190\,MHz, adopting $\Delta R\sim1$\,pc (the minimum emitter radius), $T_e=10^4$\,K, and $f_V=1$ yields an electron column upper limit $\NeFFA\lesssim9\times10^{20}\,{\rm cm^{-2}}$ ($\lesssim5\times10^{20}\,{\rm cm^{-2}}$ for $\Delta R=0.3$\,pc) in front of the 190\,MHz emitter. Photoelectric absorption reaches unit optical depth at 2\,keV for $\NH\simeq2.3\times10^{22}\,{\rm cm^{-2}}$ \citep{1983ApJ...270..119M}. The literature X-ray fits to J0928+2921 and J1154+0650 give $\log(\NH/{\rm cm^{-2}})=22.95^{+0.13}_{-0.20}$ and $22.56^{+0.16}_{-0.17}$, respectively \citep{2026ApJ..1012L...7C}. For J0928+2921, $\NeFFA$ is at least 2.0\,dex below its measured X-ray column ($\NH\approx9\times10^{22}\,{\rm cm^{-2}}$), and for J1200+3312 and J0923+4157 it is 1.0--2.0 and 2.0--3.0\,dex below the total hydrogen columns inferred from their broad Balmer lines ($\NH\sim10^{22}$--$10^{24}\,{\rm cm^{-2}}$). Even for a low ionization fraction $x_e\sim0.1$, the equivalent hydrogen column along the 190\,MHz sight line ($\NeFFA/x_e\lesssim10^{22}\,{\rm cm^{-2}}$) remains well below the dense gas column of J0923+4157, confirming that the 190\,MHz emission escapes outside the dense envelope (a compact GHz core absorbed at 190\,MHz could still reside behind the Balmer column). For J1047+0739, the emission-measure fit of \citet{2026arXiv261137832A} gives $\NeFFA=(0.4$--$1.7)\times10^{22}\,{\rm cm^{-2}}$, while the three \chandra{} observations require $\NH\gtrsim1.34\times10^{24}\,{\rm cm^{-2}}$ if the intrinsic corona follows the adopted bolometric correction. We fix the intrinsic rest-frame 2--10\,keV luminosity ($\log L_{X,{\rm exp}}=43.16$) and $\Gamma=1.8$, fold the transmitted spectrum through each response, and profile the joint observed 0.5--8\,keV W statistic to $\Delta W=9$. The model includes Galactic absorption and a fully covering neutral source screen with photoelectric absorption and Thomson scattering out of the beam. This direct-continuum limit does not include reflection, photons scattered into the beam, or scatter in the bolometric correction. Applying the same prescription to J1025+1402 gives $\NH\gtrsim4.7\times10^{23}\,{\rm cm^{-2}}$. The measured X-ray columns of J0928+2921 and J1154+0650 would correspond to $A_V\simeq41$ and 16\,mag for the Galactic gas-to-dust ratio \citep{2009MNRAS.400.2050G}, while both show broad Balmer lines and a blue ultraviolet continuum, so the absorber is dust-poor, as in high-redshift LRDs \citep{2025MNRAS.538.1921M}.

\section{Energy of the radio plasma and binding energy of the gas}
\label{app:energy}

For synchrotron emission where relativistic electrons with Lorentz factor $\gamma$ radiate at characteristic frequency $\nu=\gamma^2\nu_{\rm L}$ (with gyrofrequency $\nu_{\rm L}=eB/[2\pi m_ec]$), the total energy stored in relativistic electrons radiating between rest-frame frequencies $\nu_1=10$\,MHz and $\nu_2=10$\,GHz is given by
\begin{equation}
E_e=\frac{6\pi m_ec}{\sigma_{\rm T}}\left(\frac{e}{2\pi m_ec}\right)^{1/2}B^{-3/2}\int_{\nu_1}^{\nu_2} L_\nu\,\nu^{-1/2}\,d\nu .
\label{eq:synch_energy}
\end{equation}
The total energy stored in relativistic particles and magnetic fields within a spherical volume $V=4\pi R^3/3$, $E_{\rm tot}=(1+k)E_e+B^2V/(8\pi)$, attains its minimum $E_{\rm min}$ at the equipartition magnetic field $B_{\rm eq}=[6\pi(1+k)E_eB^{3/2}/V]^{2/7}$, where $k$ is the energy ratio of relativistic protons to electrons ($k=0$ for an electron--positron plasma and $k=100$ for heavy-particle equipartition). We evaluate $E_{\rm min}$ at the minimum emitter radius $R=R_{\rm min}$ corresponding to the brightness temperature limit and using the measured spectral indices (Table~\ref{tab:energy}). Because $B_{\rm eq}\propto R^{-6/7}$, the minimum total energy scales as $E_{\rm min}\propto B_{\rm eq}^2 V \propto R^{9/7}\propto T_{\rm b}^{-9/14}$, accounting for the $+0.64$\,dex increase between $T_{\rm b}=10^{12}$ and $10^{11}$\,K in Table~\ref{tab:energy}.

For the integral $\int_{\nu_1}^{\nu_2} L_\nu\nu^{-1/2}\,d\nu \propto (\nu_2^{\alpha+0.5} - \nu_1^{\alpha+0.5})/(\alpha+0.5)$, steep-spectrum sources ($\alpha<-0.5$, namely J1200+3312 and J0928+2921) are weighted toward the lower bound $\nu_1=10$\,MHz. Raising $\nu_1$ to 100\,MHz lowers $\log E_{\rm min}$ in J1200+3312 by only 0.13\,dex (from 51.13 to 51.00 at $T_{\rm b}=10^{12}$\,K, $k=0$), whereas any spectral extension below 10\,MHz increases $E_{\rm min}$. By contrast, for the flat-spectrum source J0923+4157 ($\alpha=-0.30>-0.5$), integrating across 10\,MHz--10\,GHz is weighted toward $\nu_2=10$\,GHz. Because its flat spectrum and multi-year gigahertz variability may arise from a compact, self-absorbed core superimposed on the parsec-scale 190\,MHz emitter (Section~\ref{sec:test}), assigning the entire 10\,GHz luminosity to a homogeneous sphere of radius $R_{\rm min}=1.17$\,pc would overestimate the energy of the extended 190\,MHz component alone. To isolate the parsec-scale emitter conservatively, we recompute $E_{\rm min}$ for J0923+4157 using either only the observed low-frequency band (100--400\,MHz with $\alpha=-0.30$) or an optically thin steep-spectrum component ($\alpha=-0.70$ over 100\,MHz--10\,GHz) anchored to the rest-frame 190\,MHz luminosity. These reduce $\log E_{\rm min}$ ($k=0$) by only 0.44 and 0.22\,dex, respectively, yielding $\log(E_{\rm min}/{\rm erg})=50.77$ and 50.99 at $T_{\rm b}=10^{12}$\,K (and 51.41 and 51.64 at $T_{\rm b}=10^{11}$\,K), still comparable to or exceeding the gas binding energy at $R_{\rm BLR}$.

For comparison, assuming a spherical gas envelope of column density $\NH$ fully covering the nucleus at radius $R$, the total gas mass is $M_{\rm gas}=4\pi R^2\NH\,(1.4\,m_p)$ (including helium), with gravitational binding energy $E_{\rm bind}=GM_{\rm BH}M_{\rm gas}/R$ and dynamical timescale $t_{\rm dyn}=R/\sqrt{GM_{\rm BH}/R}$. At fixed $\NH$, $E_{\rm bind}\propto R$. We evaluate these parameters at the broad-line region radius $R_{\rm BLR}$ \citep{2013ApJ...767..149B} and at $10\,R_{\rm BLR}$, adopting the broad Balmer columns from \citet{2026ApJ..1012L...7C} for J1200+3312 and J0923+4157, and the measured X-ray column for J0928+2921. As shown in Table~\ref{tab:energy}, the minimum plasma energy is comparable to or exceeds the gas binding energy at $R_{\rm BLR}$ ($E_{\rm min}/E_{\rm bind}\sim0.3$--$76$ for the broadband values, and $\sim0.6$--$27$ or $\sim1.0$--$46$ under the narrow-band or $\alpha=-0.70$ estimates for J0923+4157). $E_{\rm bind}$ surpasses $E_{\rm min}$ only if the dense gas lies at $\ge10\,R_{\rm BLR}$ (at fixed $\NH$) near the upper end of the allowed column range, yet $10\,R_{\rm BLR}\approx0.11$--$0.13$\,pc remains far inside $R_{\rm min}>1.15$\,pc and raises $M_{\rm gas}/t_{\rm dyn}\propto R^{1/2}$ by a factor of 3.2. Because the synchrotron plasma is powered by shock dissipation of a bulk outflow with kinetic energy $E_{\rm k}\ge E_{\rm min}$, a sub-relativistic outflow at $v\approx0.1c$ carries a mechanical momentum $p_{\rm out}=2E_{\rm k}/v\ge 2E_{\rm min}/v\sim10^{42}\,{\rm g\,cm\,s^{-1}}$ at $T_{\rm b}=10^{12}$\,K ($k=0$), exceeding the lower end of the escape-momentum range $p_{\rm esc}=M_{\rm gas}v_{\rm esc}$ ($v_{\rm esc}=\sqrt{2GM_{\rm BH}/R_{\rm BLR}}$) and reaching or exceeding the upper end for $T_{\rm b}=10^{11}$\,K or realistic shock efficiencies. A relativistic jet ($v\approx c$) carries $20\times$ less momentum per unit kinetic energy ($p=E_{\rm k}/c$), but it is inherently collimated (already breaking spherical covering) and leaves the energy and multi-decade timescale bounds unchanged. Evaluating the single-dynamical-time power condition with expansion time $t_{\rm radio}=R_{\rm min}/(0.1c)=38.3$\,yr in J0923+4157 and $37.4$\,yr in J1200+3312 at $T_{\rm b}=10^{12}$\,K gives minimum synchrotron powers $P_{\rm min}=E_{\rm min}/t_{\rm radio}=1.36\times10^{42}$ and $1.14\times10^{42}\,{\rm erg\,s^{-1}}$ ($k=0$), compared with $E_{\rm bind}/t_{\rm dyn}=4.8\times10^{41}$--$4.8\times10^{42}$ and $9.1\times10^{42}$--$9.1\times10^{43}\,{\rm erg\,s^{-1}}$ across their Balmer column ranges. Because $t_{\rm radio}$ scales linearly with $R_{\rm min}$, lowering $T_{\rm b}$ alone yields only $P_{\rm min}\propto R_{\rm min}^{2/7}$ (a factor of 1.39 from $10^{12}$ to $10^{11}$\,K). For shock acceleration efficiency $\epsilon_e$, the outflow mechanical power $P_{\rm out}=P_{\rm min}/\epsilon_e$ exceeds $E_{\rm bind}/t_{\rm dyn}$ across the full column range of J0923+4157 for $\epsilon_e\le0.1$ ($2.8$--$28\times$ at $T_{\rm b}=10^{12}$\,K, $k=0$). In J1200+3312, $\epsilon_e\le0.1$ suffices at $\NH=10^{22}\,{\rm cm^{-2}}$ ($1.2\times$), whereas at $\NH=10^{23}\,{\rm cm^{-2}}$ matching $E_{\rm bind}/t_{\rm dyn}$ requires either $\epsilon_e\lesssim0.012$ or proton loading $k\gtrsim37$ at $\epsilon_e=0.1$ (since $E_{\rm min}\propto(1+k)^{4/7}$, reaching $1.7\times$ for $k=100$). Comparing the momentum flux $\dot{p}_{\rm out}=2P_{\rm out}/v$ with shell gravity $F_{\rm grav}=GM_{\rm BH}M_{\rm gas}/R_{\rm BLR}^2$ introduces an additional factor of $2v_{\rm orb}/v$ ($0.11$ in J0923+4157 and $0.61$ in J1200+3312 for $v=0.1c$). Thus at $\epsilon_e=0.1$ and $k=0$, $\dot{p}_{\rm out}$ exceeds $F_{\rm grav}$ at the low-column end of J0923+4157 ($3.2\times$), while heavy-particle loading ($k=100$) drives $\dot{p}_{\rm out}$ above $F_{\rm grav}$ across the entire Balmer column range of both sources ($4.5$--$45\times$ in J0923+4157 and $1.1$--$11\times$ in J1200+3312). Maintaining a closed shell against dynamical dispersal at $R_{\rm BLR}$ would therefore require replenishment at $M_{\rm gas}/t_{\rm dyn}=0.18$--$2.7\,M_\odot\,{\rm yr^{-1}}$, or 4--90 times the nominal ($\eta=0.1$) accretion rate $\dot{M}_{\rm acc}=\Lbol/(0.1c^2)$. The physical implication differs between the two sources. For J0923+4157 ($\lambda_{\rm Edd}=0.18$, $\dot{M}_{\rm Edd}\approx0.16\,M_\odot\,{\rm yr^{-1}}$), the required $M_{\rm gas}/t_{\rm dyn}=0.27$--$2.7\,M_\odot\,{\rm yr^{-1}}$ equals $(1.6$--$16)\,\dot{M}_{\rm Edd}$, which is genuinely super-Eddington if supplied by the accretion inflow. This matches photon-trapped, low-radiative-efficiency ($\eta\sim10^{-3}$--$0.01$) thick-disk accretion \citep{2025MNRAS.544.3407K}, but requires $\Lbol$ or $M_{\rm BH}$ to be offset by $\sim1$\,dex given the nominal sub-Eddington $\lambda_{\rm Edd}$. For J1200+3312 ($\lambda_{\rm Edd}=0.0075$, $\dot{M}_{\rm Edd}\approx5.7\,M_\odot\,{\rm yr^{-1}}$), the same $M_{\rm gas}/t_{\rm dyn}=0.18$--$1.8\,M_\odot\,{\rm yr^{-1}}$ amounts to only $(0.03$--$0.31)\,\dot{M}_{\rm Edd}$. At this sub-Eddington rate, a standard thin disk applies ($\eta\approx0.1$) and photon trapping is inaccessible without revising $M_{\rm BH}$ downward by $>1$\,dex. Lowering $M_{\rm BH}$ simultaneously reduces $E_{\rm bind}\propto M_{\rm BH}$ and lengthens $t_{\rm dyn}\propto M_{\rm BH}^{-1/2}$, driving $M_{\rm gas}/t_{\rm dyn}\propto M_{\rm BH}^{1/2}$ lower while also shrinking the binding energy, so it still does not rescue a closed shell. Conversely, if $\Lbol$ is underestimated by 1--2\,dex due to dense-gas attenuation or bolometric-correction bias, the nominal accretion rate $\dot{M}_{\rm acc}=\Lbol/(0.1c^2)$ rises proportionally (narrowing the replenishment excess and relaxing the need for low $\eta$), while the empirical radius $R_{\rm BLR}\propto L^{0.53}$ shifts outward as well. Alternatively, the replenishment need not pass through the black hole accretion disk, because local circulation or fountain flows at $R_{\rm BLR}$ could rebuild the shell while only a small fraction accretes, decoupling the mass supply from $\eta$. Sustaining a closed shell at $R_{\rm BLR}$ in J1200+3312 therefore requires either 1--2\,dex revisions to $\Lbol$ or $M_{\rm BH}$, or a circulating mass supply decoupled from accretion. In both sources, if virial black hole masses are overestimated by up to 1\,dex due to electron scattering \citep{2026Natur.649..574R}, $E_{\rm bind}$ decreases proportionally, $p_{\rm esc}\propto M_{\rm BH}^{1/2}$ drops by 0.5\,dex, and the 1\,dex higher $\lambda_{\rm Edd}$ promotes radiation-pressure blowout, further disfavoring a static, fully covering envelope at $R_{\rm BLR}$ in these parsec-scale radio emitters.

\def\localTableNotes{The energy-ratio row spans both adopted brightness temperatures and the listed gas-column range at $R_{\rm BLR}$ for $k=0$. B marks the Balmer column of \citet{2026ApJ..1012L...7C} and X the \epfxt{} column. Ranges follow the range of $\NH$. $p_{\rm out}=2E_{\rm min}/v$ is the minimum mechanical momentum of a sub-relativistic outflow of speed $v=0.1c$ powering the synchrotron plasma (with bulk kinetic energy $E_{\rm k}\ge E_{\rm min}$, evaluated at $R_{\rm min}$ for $10^{12}$\,K, $k=0$), and $v_{\rm esc}$ is the escape speed at $R_{\rm BLR}$. For J0923+4157, restricting the synchrotron integral to 100--400\,MHz (or adopting an optically thin $\alpha=-0.70$ over 100\,MHz--10\,GHz anchored at 190\,MHz) lowers $\log E_{\rm min}$ ($k=0$) by 0.44 (or 0.22)\,dex (Appendix~\ref{app:energy}).}
\begin{deluxetable}{lccc}
\tabletypesize{\scriptsize}
\setlength{\tabcolsep}{2pt}
\tablewidth{0pt}
\tablecaption{Radio plasma and dense gas in three VBLGPs.\label{tab:energy}}
\tablehead{ & J1200+3312 & J0923+4157 & J0928+2921 }
\startdata
$\log(M_{\rm BH}/M_\odot)$ & 8.41 & 6.86 & 7.76 \\
$R_{\rm BLR}$ (pc) & 0.0134 & 0.0109 & 0.0196 \\
$\log(\NH/{\rm cm^{-2}})$ & 22--23 (B) & 23--24 (B) & 22.95 (X) \\
$M_{\rm gas}(R_{\rm BLR})$ ($M_\odot$) & 0.25--2.5 & 1.7--17 & 4.8 \\
$\log E_{\rm bind}(R_{\rm BLR})$ (erg) & 50.6--51.6 & 50.0--51.0 & 51.1 \\
$\log E_{\rm bind}(10\,R_{\rm BLR})$ (erg) & 51.6--52.6 & 51.0--52.0 & 52.1 \\
$t_{\rm dyn}(R_{\rm BLR})$ (yr) & 1.4 & 6.3 & 5.4 \\
$R_{\rm min}(10^{12}\,{\rm K})$ (pc) & 1.15 & 1.17 & 0.61 \\
$B_{\rm eq}$ (mG) & 8.8 & 9.4 & 10.5 \\
$\log E_{\rm min}$, $k=0$ (erg) & 51.13 & 51.21 & 50.45 \\
$\log E_{\rm min}$, $k=100$ (erg) & 52.27 & 52.36 & 51.60 \\
$R_{\rm min}(10^{11}\,{\rm K})$ (pc) & 3.62 & 3.71 & 1.92 \\
$\log E_{\rm min}$, $k=0$ (erg) & 51.77 & 51.86 & 51.09 \\
$\log(E_{\rm min}/E_{\rm bind})$ & $-0.5$ to $1.2$ & $0.2$ to $1.9$ & $-0.6$ to $0.0$ \\
$\log p_{\rm out}(0.1c)$ (${\rm g\,cm\,s^{-1}}$) & 41.95 & 42.04 & 41.28 \\
$\log M_{\rm gas}v_{\rm esc}$ (${\rm g\,cm\,s^{-1}}$) & 41.8--42.8 & 41.9--42.9 & 42.7 \\
$\dot M_{\rm acc}$ ($M_\odot\,{\rm yr^{-1}}$) & 0.043 & 0.029 & 0.087 \\
$M_{\rm gas}/t_{\rm dyn}$ ($M_\odot\,{\rm yr^{-1}}$) & 0.18--1.8 & 0.27--2.7 & 0.9 \\
\enddata
\tablecomments{\localTableNotes}
\end{deluxetable}

\section{Catalog of the 44 local analogs}
\label{app:catalog}

Table~\ref{tab:master44} compiles the multi-wavelength properties of the 44 local LRD analogs at $0.10\le z\le0.88$ across six parent samples, as homogenized by \citet{2026arXiv261134144W} and \citet{2026arXiv261137832A}. Eight sources are detected in radio surveys (LoTSS, VLASS, VLA), and 21 have adopted apparent X-ray constraints from \epfxt{}, eRASS:3, or \chandra{}. J0850+3030 contributes to the BB analysis but lacks a BD constraint because broad H$\alpha$ is not significantly detected \citep{2026ApJ..1012L...7C}.

\def\localTableNotes{Source is the abbreviated coordinate name and $z$ is the spectroscopic redshift. Sample identifies the parent sample: L25 \citep{2025ApJ...980L..34L}, L26b \citep{2026ApJ...997..364L}, L26c \citep{2026ApJ..1012...75L}, D26 \citep{2026A&A...709L..11D}, C26b \citep{2026ApJ...999...30C}, and P26 \citep{2026arXiv260514233P}. $\Lbol$ is the bolometric luminosity adopted from the parent samples (in units of erg\,s$^{-1}$). $\log M_{\rm BH}$ is the virial black hole mass (in units of $M_\odot$) derived from broad H$\alpha$ following \citet{2026arXiv261134144W} and \citet{2026arXiv261137832A}. $\lambda_{\rm Edd}=\Lbol/L_{\rm Edd}$ is the Eddington ratio, where $L_{\rm Edd}=1.26\times10^{38}(M_{\rm BH}/M_\odot)\,{\rm erg\,s^{-1}}$. Sources lacking $M_{\rm BH}$ measurements have $\lambda_{\rm Edd}=\ldots$. $\Rbol=\nu L_\nu(1.4\,{\rm GHz})/\Lbol$ is the rest-frame radio efficiency. Radio marks a detection ($\checkmark$) or no reported detection ($\times$). X-ray identifies the adopted instrument or survey (EP: \epfxt{}, Ch: \chandra{}, eR3: eRASS:3). $L_X^{\rm app}$ is the apparent rest-frame 2--10\,keV luminosity corrected for Galactic absorption, and $\Delta_X^{\rm app}=\log(L_{X,{\rm exp}}/L_X^{\rm app})$ is its deficit relative to the adopted bolometric prediction. X-class is weak for a deficit of at least 0.5\,dex, normal for a measured deficit below 0.5\,dex, and U for a lower limit below this threshold. Logarithms are base ten, inequality signs denote limits, and three dots ($\ldots$) indicate unavailable values. The broad Balmer decrement (BD), $F_{\mathrm{H}\alpha,\mathrm{b}}/F_{\mathrm{H}\beta,\mathrm{b}}$, comes from (a) \citet{2026ApJ..1012L...7C}, (b) L26b, (c) the ratio of broad-line luminosities in L26c Table~B.1, or (d) our spectral fits following \citet{2026ApJ..1012L...7C}. The Balmer break strength (BB), the red-to-blue continuum ratio defined in Appendix~\ref{app:balmer}, comes from (e) L26c Table~1 or (f) our narrow-window measurement. Optical errors are quoted where available. For J1717+3807 the published BB uncertainty is $<0.05$ (quoted as 0.0 at one decimal place in L26c).}
\begin{deluxetable}{lccccccccccccc}
\tabletypesize{\scriptsize}
\setlength{\tabcolsep}{2pt}
\tablewidth{0pt}
\tablecaption{Multi-wavelength properties of the 44 local LRD analogs.\label{tab:master44}}
\tablehead{Source & $z$ & Sample & $\log\Lbol$ & $\log M_{\rm BH}$ & $\lambda_{\rm Edd}$ & $\log\Rbol$ & Radio & X-ray & $\log L_X^{\rm app}$ & $\Delta_X^{\rm app}$ & X-class & BD & BB \\
 & & & (${\rm erg\,s^{-1}}$) & ($M_\odot$) & & & & & (${\rm erg\,s^{-1}}$) & (dex) & & & }
\startdata
J0009+0811 & 0.372 & L26c & 44.11 & \ldots & \ldots & $<$$-$5.56 & $\times$ & \ldots & \ldots & \ldots & \ldots & $18.19_{-3.82}^{+3.44}$\textsuperscript{c} & $1.1\pm0.2$\textsuperscript{e} \\
J0035+0848 & 0.242 & L25 & 44.07 & 6.99 & 0.095 & $<$$-$5.91 & $\times$ & EP & $<42.50$ & $>0.49$ & U & $>13.16$\textsuperscript{a} & $0.97\pm0.03$\textsuperscript{f} \\
J0129+0628 & 0.247 & L26c & 43.89 & 6.40 & 0.25 & $<$$-$5.73 & $\times$ & \ldots & \ldots & \ldots & \ldots & $33.83_{-7.43}^{+9.08}$\textsuperscript{c} & $0.9\pm0.1$\textsuperscript{e} \\
J0243+0349 & 0.458 & L26c & 44.03 & \ldots & \ldots & $<$$-$5.21 & $\times$ & \ldots & \ldots & \ldots & \ldots & $15.10\pm2.37$\textsuperscript{c} & $1.0\pm0.4$\textsuperscript{e} \\
J0716+5433 & 0.291 & P26 & \ldots & 6.97 & \ldots & \ldots & $\times$ & \ldots & \ldots & \ldots & \ldots & $9.91_{-0.70}^{+0.81}$\textsuperscript{d} & $1.11\pm0.06$\textsuperscript{f} \\
J0826$-$0100 & 0.627 & L26c & 44.85 & \ldots & \ldots & $<$$-$5.24 & $\times$ & eR3 & $<43.89$ & $>-0.21$ & U & $10.65_{-2.30}^{+2.77}$\textsuperscript{c} & $1.6\pm0.3$\textsuperscript{e} \\
J0829+1312 & 0.399 & L26c & 44.58 & 6.85 & 0.43 & $<$$-$5.86 & $\times$ & eR3 & $<43.53$ & $>-0.08$ & U & $21.73_{-2.97}^{+3.68}$\textsuperscript{c} & $0.7\pm0.1$\textsuperscript{e} \\
J0850+3030 & 0.280 & L25 & 43.41 & 6.29 & 0.1 & $<$$-$5.18 & $\times$ & EP & $<42.66$ & $>-0.30$ & U & \ldots & $0.95\pm0.10$\textsuperscript{f} \\
J0852$-$0411 & 0.370 & D26 & 45.00 & 7.97 & 0.085 & $<$$-$5.53 & $\times$ & eR3 & $43.28$ & $0.52$ & weak & $2.93_{-0.22}^{+0.23}$\textsuperscript{d} & $1.18\pm0.03$\textsuperscript{f} \\
J0923+4157 & 0.323 & L25 & 44.22 & 6.86 & 0.18 & $-$4.70 & $\checkmark$ & EP & $<42.45$ & $>0.68$ & weak & $6.66_{-0.46}^{+0.51}$\textsuperscript{a} & $1.46\pm0.06$\textsuperscript{f} \\
J0928+2921 & 0.293 & L25 & 44.69 & 7.76 & 0.068 & $-$5.99 & $\checkmark$ & EP & $43.87$ & $-0.33$ & normal & $3.45_{-0.10}^{+0.11}$\textsuperscript{a} & $0.90\pm0.01$\textsuperscript{f} \\
J0929$-$0251 & 0.340 & D26 & 45.07 & 8.96 & 0.01 & $<$$-$5.68 & $\times$ & eR3 & $<43.41$ & $>0.44$ & U & $20.02_{-1.70}^{+2.17}$\textsuperscript{d} & $1.21\pm0.04$\textsuperscript{f} \\
J0944$-$0249 & 0.662 & L26c & 45.21 & \ldots & \ldots & $<$$-$5.13 & $\times$ & eR3 & $<43.95$ & $>0.01$ & U & $10.96_{-0.56}^{+0.43}$\textsuperscript{c} & $1.7\pm0.2$\textsuperscript{e} \\
J1017+3114 & 0.671 & L26c & 44.65 & \ldots & \ldots & $<$$-$5.61 & $\times$ & eR3 & $<43.89$ & $>-0.38$ & U & \ldots & $1.3\pm0.2$\textsuperscript{e} \\
J1022+0841 & 0.223 & L26b & 44.24 & 6.74 & 0.25 & $<$$-$6.27 & $\times$ & eR3 & $<42.83$ & $>0.32$ & U & $33.50\pm3.50$\textsuperscript{b} & $1.51\pm0.30$\textsuperscript{f} \\
J1025+1402 & 0.101 & L26b & 43.87 & 6.52 & 0.18 & $<$$-$6.55 & $\times$ & Ch & $<41.13$ & $>1.67$ & weak & $16.90\pm1.80$\textsuperscript{b} & $1.47\pm0.12$\textsuperscript{f} \\
J1025+5028 & 0.882 & L26c & 45.30 & \ldots & \ldots & $<$$-$6.13 & $\times$ & \ldots & \ldots & \ldots & \ldots & $13.25_{-2.62}^{+1.53}$\textsuperscript{c} & $1.5\pm0.2$\textsuperscript{e} \\
J1042+3721 & 0.608 & L26c & 44.91 & \ldots & \ldots & $<$$-$6.08 & $\times$ & eR3 & $<43.76$ & $>-0.03$ & U & $13.65_{-1.16}^{+1.09}$\textsuperscript{c} & $1.3\pm0.3$\textsuperscript{e} \\
J1047+0739 & 0.168 & L26b & 44.26 & 6.76 & 0.25 & $-$5.73 & $\checkmark$ & Ch & $<40.88$ & $>2.28$ & weak & $8.30\pm0.90$\textsuperscript{b} & $1.26\pm0.04$\textsuperscript{f} \\
J1051$-$0626 & 0.380 & D26 & 45.24 & 8.02 & 0.13 & $-$5.31 & $\checkmark$ & eR3 & $<43.34$ & $>0.64$ & weak & $>20.61$\textsuperscript{d} & $1.87\pm0.17$\textsuperscript{f} \\
J1056+2754 & 0.462 & L26c & 44.29 & \ldots & \ldots & $<$$-$5.60 & $\times$ & eR3 & $<43.60$ & $>-0.41$ & U & $29.76_{-10.50}^{+9.95}$\textsuperscript{c} & $1.1\pm0.3$\textsuperscript{e} \\
J1059+3149 & 0.499 & L26c & 44.58 & \ldots & \ldots & $<$$-$5.89 & $\times$ & Ch & $<42.41$ & $>1.04$ & weak & \ldots & $1.5\pm0.6$\textsuperscript{e} \\
J1119+0219 & 0.468 & L26c & 44.20 & \ldots & \ldots & $<$$-$5.11 & $\times$ & eR3 & $<43.47$ & $>-0.36$ & U & $16.29_{-4.27}^{+4.28}$\textsuperscript{c} & $0.9\pm0.2$\textsuperscript{e} \\
J1137+5520 & 0.436 & L26c & 43.99 & 6.56 & 0.21 & $<$$-$5.58 & $\times$ & \ldots & \ldots & \ldots & \ldots & $28.77_{-9.41}^{+8.76}$\textsuperscript{c} & $0.8\pm0.4$\textsuperscript{e} \\
J1154+0650 & 0.269 & L25 & 44.52 & 7.62 & 0.062 & $<$$-$5.50 & $\times$ & EP & $43.37$ & $0.03$ & normal & $3.47_{-0.44}^{+0.56}$\textsuperscript{a} & $0.98\pm0.08$\textsuperscript{f} \\
J1200+3312 & 0.303 & L25 & 44.38 & 8.41 & 0.0075 & $-$5.23 & $\checkmark$ & EP & $42.56$ & $0.71$ & weak & $7.21_{-1.14}^{+1.58}$\textsuperscript{a} & $1.25\pm0.03$\textsuperscript{f} \\
J1222+3602 & 0.301 & L25 & 44.09 & 6.69 & 0.2 & $<$$-$5.89 & $\times$ & \ldots & \ldots & \ldots & \ldots & $4.31_{-0.87}^{+1.09}$\textsuperscript{d} & $0.96\pm0.09$\textsuperscript{f} \\
J1321$-$0214 & 0.224 & L26c & 43.59 & \ldots & \ldots & $<$$-$4.50 & $\times$ & eR3 & $<42.87$ & $>-0.34$ & U & $15.77\pm2.44$\textsuperscript{c} & $0.6\pm0.1$\textsuperscript{e} \\
J1343+3934 & 0.293 & L26c & 43.89 & 6.11 & 0.48 & $<$$-$5.72 & $\times$ & \ldots & \ldots & \ldots & \ldots & $12.07_{-1.77}^{+1.78}$\textsuperscript{c} & $0.8\pm0.2$\textsuperscript{e} \\
J1423+5202 & 0.624 & L26c & 44.80 & \ldots & \ldots & $<$$-$5.93 & $\times$ & \ldots & \ldots & \ldots & \ldots & $10.97_{-1.74}^{+1.54}$\textsuperscript{c} & $3.1\pm1.5$\textsuperscript{e} \\
J1502+0250 & 0.291 & L26c & 43.95 & 6.27 & 0.38 & $<$$-$5.34 & $\times$ & \ldots & \ldots & \ldots & \ldots & $43.00\pm10.76$\textsuperscript{c} & $0.9\pm0.1$\textsuperscript{e} \\
J1611+0917 & 0.695 & L26c & 44.93 & \ldots & \ldots & $<$$-$5.64 & $\times$ & \ldots & \ldots & \ldots & \ldots & $17.55_{-6.92}^{+1.33}$\textsuperscript{c} & $1.4\pm0.2$\textsuperscript{e} \\
J1620+3148 & 0.410 & L26c & 43.29 & \ldots & \ldots & $<$$-$4.76 & $\times$ & \ldots & \ldots & \ldots & \ldots & $11.96_{-6.04}^{+4.77}$\textsuperscript{c} & $1.2\pm1.1$\textsuperscript{e} \\
J1641+0708 & 0.535 & L26c & 44.62 & \ldots & \ldots & $<$$-$5.32 & $\times$ & \ldots & \ldots & \ldots & \ldots & $21.11_{-2.36}^{+2.43}$\textsuperscript{c} & $2.0\pm1.4$\textsuperscript{e} \\
J1642+0426 & 0.729 & L26c & 45.21 & \ldots & \ldots & $<$$-$5.07 & $\times$ & \ldots & \ldots & \ldots & \ldots & \ldots & $1.3\pm0.1$\textsuperscript{e} \\
J1646+1426 & 0.707 & L26c & 45.17 & \ldots & \ldots & $<$$-$6.14 & $\times$ & \ldots & \ldots & \ldots & \ldots & $10.77_{-1.87}^{+0.87}$\textsuperscript{c} & $1.5\pm0.2$\textsuperscript{e} \\
J1654+0337 & 0.641 & L26c & 45.04 & \ldots & \ldots & $<$$-$5.03 & $\times$ & \ldots & \ldots & \ldots & \ldots & $12.32_{-2.10}^{+1.49}$\textsuperscript{c} & $2.7\pm0.8$\textsuperscript{e} \\
J1717+3807 & 0.196 & L26c & 44.42 & 7.11 & 0.16 & $-$5.56 & $\checkmark$ & \ldots & \ldots & \ldots & \ldots & $22.95_{-8.19}^{+5.88}$\textsuperscript{c} & $0.8\,(<0.05)$\textsuperscript{e} \\
J1909+5831 & 0.427 & L26c & 44.11 & 6.30 & 0.51 & $<$$-$5.49 & $\times$ & \ldots & \ldots & \ldots & \ldots & $33.43_{-13.60}^{+26.66}$\textsuperscript{c} & $1.4\pm0.7$\textsuperscript{e} \\
J2048$-$0024 & 0.433 & C26b & 47.18 & 10.20 & 0.076 & $-$6.60 & $\checkmark$ & \ldots & \ldots & \ldots & \ldots & \ldots & $1.72\pm0.08$\textsuperscript{f} \\
J2127$-$0448 & 0.584 & L26c & 44.81 & \ldots & \ldots & $<$$-$4.95 & $\times$ & \ldots & \ldots & \ldots & \ldots & $6.34_{-1.22}^{+1.15}$\textsuperscript{c} & $1.7\pm0.7$\textsuperscript{e} \\
J2146+1028 & 0.250 & D26 & 45.25 & 7.86 & 0.2 & $-$5.87 & $\checkmark$ & \ldots & \ldots & \ldots & \ldots & $>27.01$\textsuperscript{d} & $1.76\pm0.06$\textsuperscript{f} \\
J2255+1542 & 0.427 & L26c & 43.99 & \ldots & \ldots & $<$$-$5.35 & $\times$ & \ldots & \ldots & \ldots & \ldots & $20.55_{-6.07}^{+7.60}$\textsuperscript{c} & $1.2\pm0.8$\textsuperscript{e} \\
J2357$-$1128 & 0.300 & D26 & 45.33 & 6.85 & 2.4 & $<$$-$5.54 & $\times$ & \ldots & \ldots & \ldots & \ldots & \ldots & $1.86\pm0.18$\textsuperscript{f} \\
\enddata
\tablecomments{\localTableNotes}
\end{deluxetable}

\clearpage
\makeatletter\@two@coltrue\makeatother
\twocolumngrid
\bibliographystyle{aasjournalv7.1}
\bibliography{ref}

@ARTICLE{2026A&A...715L...3A,
       author = {{An}, Tao and {Lin}, Ruqiu and {Wang}, Ailing},
        title = "{A radio counterpart of the local little red dot J092359+415736}",
      journal = {\aap},
         year = 2026,
        month = nov,
       volume = {715},
          eid = {L3},
        pages = {L3},
          doi = {10.1051/0004-6361/202662378},
archivePrefix = {arXiv},
       eprint = {2610.17559},
 primaryClass = {astro-ph.GA},
       adsurl = {https://scixplorer.org/abs/2026A&A...715L...3A}
}

@ARTICLE{2026arXiv261137832A,
       author = {{An}, Tao and {Wang}, Ailing and {Lin}, Ruqiu},
        title = "{Radio constraints on obscuring columns in local LRD analogues}",
      journal = {arXiv e-prints},
         year = 2026,
        month = nov,
          eid = {arXiv:2611.37832},
        pages = {arXiv:2611.37832},
          doi = {10.48550/arXiv.2611.37832},
archivePrefix = {arXiv},
       eprint = {2611.37832},
 primaryClass = {astro-ph.GA},
       adsurl = {https://scixplorer.org/abs/2026arXiv261137832A}
}

@ARTICLE{2026arXiv260821522B,
       author = {{Barrufet}, L. and {Dunlop}, J.~S. and {Hamadouche}, M.~L. and {Mezcua}, M. and {Herrero-Carrion}, D. and {Santos-Lleo}, M. and {Gottumukkala}, R. and {Spinoso}, D. and {Donnan}, C.~T.},
        title = "{Beyond orientation: Evidence for distinct physical regimes among Little Red Dots and Little Blue Dots}",
      journal = {arXiv e-prints},
         year = 2026,
        month = aug,
          eid = {arXiv:2608.21522},
        pages = {arXiv:2608.21522},
          doi = {10.48550/arXiv.2608.21522},
archivePrefix = {arXiv},
       eprint = {2608.21522},
 primaryClass = {astro-ph.GA},
       adsurl = {https://scixplorer.org/abs/2026arXiv260821522B}
}

@ARTICLE{2013ApJ...767..149B,
       author = {{Bentz}, Misty C. and {Denney}, Kelly D. and {Grier}, Catherine J. and {Barth}, Aaron J. and {Peterson}, Bradley M. and {Vestergaard}, Marianne and {Bennert}, Vardha N. and {Canalizo}, Gabriela and {De Rosa}, Gisella and {Filippenko}, Alexei V. and {Gates}, Elinor L. and {Greene}, Jenny E. and {Li}, Weidong and {Malkan}, Matthew A. and {Pogge}, Richard W. and {Stern}, Daniel and {Treu}, Tommaso and {Woo}, Jong-Hak},
        title = "{The Low-luminosity End of the Radius-Luminosity Relationship for Active Galactic Nuclei}",
      journal = {\apj},
         year = 2013,
        month = apr,
       volume = {767},
       number = {2},
          eid = {149},
        pages = {149},
          doi = {10.1088/0004-637X/767/2/149},
archivePrefix = {arXiv},
       eprint = {1303.1742},
 primaryClass = {astro-ph.CO},
       adsurl = {https://scixplorer.org/abs/2013ApJ...767..149B}
}

@ARTICLE{1989ApJ...345..245C,
       author = {{Cardelli}, Jason A. and {Clayton}, Geoffrey C. and {Mathis}, John S.},
        title = "{The Relationship between Infrared, Optical, and Ultraviolet Extinction}",
      journal = {\apj},
         year = 1989,
        month = oct,
       volume = {345},
        pages = {245},
          doi = {10.1086/167900},
       adsurl = {https://scixplorer.org/abs/1989ApJ...345..245C}
}

@ARTICLE{2025A&A...701A.144C,
  author = {{Chen}, Shi-Jiang and {Buchner}, Johannes and {Liu}, Teng and {Hagen}, Scott and {Waddell}, Sophia G. H. and {Nandra}, Kirpal and {Salvato}, Mara and {Igo}, Zsofi and {Aydar}, Catarina and {Merloni}, Andrea and {Ni}, Qingling and {Kang}, Jia-Lai and {Cai}, Zhen-Yi and {Wang}, Jun-Xian and {Li}, Ruancun and {Ramos-Ceja}, Miriam E. and {Sanders}, Jeremy and {Georgakakis}, Antonis and {Zhang}, Yi},
  title = {The Average Soft X-Ray Spectra of eROSITA Active Galactic Nuclei},
  journal = {\aap},
  year = {2025},
  volume = {701},
  eid = {A144},
  pages = {A144},
  doi = {10.1051/0004-6361/202554737},
  eprint = {2506.17150},
  archiveprefix = {arXiv},
  primaryclass = {astro-ph.HE}
}

@ARTICLE{2026ApJ..1012L...7C,
       author = {{Chen}, Shi-Jiang and {Wang}, Jun-Xian and {Zheng}, Zhen-Ya and {Lin}, Ruqiu and {Ho}, Luis C. and {Cai}, Zhen-Yi and {Chen}, Chang-Hao and {Igo}, Zsofi and {Kang}, Jia-Lai and {Li}, Ruancun and {Liu}, Teng and {Ren}, Wenke and {Su}, Zhen-Bo},
        title = "{Local Analogs of Little Red Dots: Clues to the X-Ray Weakness}",
      journal = {\apjl},
         year = 2026,
        month = nov,
       volume = {1012},
       number = {1},
          eid = {L7},
        pages = {L7},
          doi = {10.3847/2041-8213/aeb93a},
archivePrefix = {arXiv},
       eprint = {2610.32430},
 primaryClass = {astro-ph.GA},
       adsurl = {https://scixplorer.org/abs/2026ApJ..1012L...7C}
}

@ARTICLE{2026ApJ...999...30C,
       author = {{Chen}, Xiaoyang and {Ichikawa}, Kohei and {Akiyama}, Masayuki and {Inayoshi}, Kohei and {Inoue}, Akio K. and {Onoue}, Masafusa and {Toba}, Yoshiki and {Zavala}, Jorge and {Bakx}, Tom and {Kawaguchi}, Toshihiro and et al.},
        title = "{A z ≃ 0.4 Galaxy Reflecting the High-redshift Little Red Dots: An Extended Starburst with an Overmassive Black Hole}",
      journal = {\apj},
         year = 2026,
        month = mar,
       volume = {999},
       number = {1},
          eid = {30},
        pages = {30},
          doi = {10.3847/1538-4357/ae3683},
archivePrefix = {arXiv},
       eprint = {2510.02801},
 primaryClass = {astro-ph.GA},
       adsurl = {https://ui.adsabs.harvard.edu/abs/2026ApJ...999...30C}
}

@ARTICLE{2026arXiv260728715D,
       author = {{D'Eugenio}, Francesco and {Pezzulli}, Gabriele and {Maiolino}, Roberto and {Marconi}, Alessandro and {Ji}, Xihan and {Ramos Almeida}, Cristina and {Ferrara}, Andrea and {Madau}, Piero and {Lin}, Xiaojing and {Acosta-Pulido}, Jos{\'e} A. and et al.},
        title = "{Misaligned or chaotic? A strong break of axial symmetry in the local LRD J1025 revealed with VLT/FORS2 spectropolarimetry}",
      journal = {arXiv e-prints},
         year = 2026,
        month = jul,
          eid = {arXiv:2607.28715},
        pages = {arXiv:2607.28715},
          doi = {10.48550/arXiv.2607.28715},
archivePrefix = {arXiv},
       eprint = {2607.28715},
 primaryClass = {astro-ph.GA},
       adsurl = {https://ui.adsabs.harvard.edu/abs/2026arXiv260728715D}
}

@ARTICLE{2026A&A...709L..11D,
       author = {{Ding}, Weiyu and {Kong}, Xu and {Guo}, Wei-Jian and {Zou}, Hu and {Wang}, Jialai and {Li}, Fujia and {Zhang}, Hongxin and {Song}, Jie and {Zhang}, Jingyi and {Li}, Niu and et al.},
        title = "{Discovery of low-redshift analogues to little red dots in DESI: A possible later evolutionary stage of compact LRDs}",
      journal = {\aap},
         year = 2026,
        month = may,
       volume = {709},
          eid = {L11},
        pages = {L11},
          doi = {10.1051/0004-6361/202557889},
archivePrefix = {arXiv},
       eprint = {2604.14551},
 primaryClass = {astro-ph.GA},
       adsurl = {https://ui.adsabs.harvard.edu/abs/2026A&A...709L..11D}
}

@ARTICLE{2008MNRAS.383..581D,
       author = {{Dong}, Xiaobo and {Wang}, Tinggui and {Wang}, Jianguo and {Yuan}, Weimin and {Zhou}, Hongyan and {Dai}, Haifeng and {Zhang}, Kai},
        title = "{Broad-line Balmer decrements in blue active galactic nuclei}",
      journal = {\mnras},
         year = 2008,
        month = jan,
       volume = {383},
       number = {2},
        pages = {581-592},
          doi = {10.1111/j.1365-2966.2007.12560.x},
archivePrefix = {arXiv},
       eprint = {0710.1458},
 primaryClass = {astro-ph},
       adsurl = {https://ui.adsabs.harvard.edu/abs/2008MNRAS.383..581D}
}

@ARTICLE{2020A&A...636A..73D,
       author = {{Duras}, F. and {Bongiorno}, A. and {Ricci}, F. and {Piconcelli}, E. and {Shankar}, F. and {Lusso}, E. and {Bianchi}, S. and {Fiore}, F. and {Maiolino}, R. and {Marconi}, A. and et al.},
        title = "{Universal bolometric corrections for active galactic nuclei over seven luminosity decades}",
      journal = {\aap},
         year = 2020,
        month = apr,
       volume = {636},
          eid = {A73},
        pages = {A73},
          doi = {10.1051/0004-6361/201936817},
archivePrefix = {arXiv},
       eprint = {2001.09984},
 primaryClass = {astro-ph.GA},
       adsurl = {https://ui.adsabs.harvard.edu/abs/2020A&A...636A..73D}
}

@ARTICLE{2026NatAs..10.1372F,
       author = {{Fu}, Shuqi and {Zhang}, Zijian and {Jiang}, Danyang and {Chen}, Jie and {Jiang}, Linhua and {Ho}, Luis C. and {Inayoshi}, Kohei and {Chen}, Kaiyuan and {Lyu}, Jianwei and {Sun}, Fengwu and et al.},
        title = "{The discovery of two little red dots in transition into quasars}",
      journal = {Nature Astronomy},
         year = 2026,
        month = sep,
       volume = {10},
       number = {9},
        pages = {1372-1386},
          doi = {10.1038/s41550-026-02885-8},
archivePrefix = {arXiv},
       eprint = {2512.02096},
 primaryClass = {astro-ph.GA},
       adsurl = {https://ui.adsabs.harvard.edu/abs/2026NatAs..10.1372F}
}

@ARTICLE{2024ApJ...964...39G,
       author = {{Greene}, Jenny E. and {Labbe}, Ivo and {Goulding}, Andy D. and {Furtak}, Lukas J. and {Chemerynska}, Iryna and {Kokorev}, Vasily and {Dayal}, Pratika and {Volonteri}, Marta and {Williams}, Christina C. and {Wang}, Bingjie and et al.},
        title = "{UNCOVER Spectroscopy Confirms the Surprising Ubiquity of Active Galactic Nuclei in Red Sources at z > 5}",
      journal = {\apj},
         year = 2024,
        month = mar,
       volume = {964},
       number = {1},
          eid = {39},
        pages = {39},
          doi = {10.3847/1538-4357/ad1e5f},
archivePrefix = {arXiv},
       eprint = {2309.05714},
 primaryClass = {astro-ph.GA},
       adsurl = {https://ui.adsabs.harvard.edu/abs/2024ApJ...964...39G}
}

@ARTICLE{2009MNRAS.400.2050G,
       author = {{G{\"u}ver}, Tolga and {{\"O}zel}, Feryal},
        title = "{The relation between optical extinction and hydrogen column density in the Galaxy}",
      journal = {\mnras},
         year = 2009,
        month = dec,
       volume = {400},
       number = {4},
        pages = {2050-2053},
          doi = {10.1111/j.1365-2966.2009.15598.x},
archivePrefix = {arXiv},
       eprint = {0903.2057},
 primaryClass = {astro-ph.GA},
       adsurl = {https://ui.adsabs.harvard.edu/abs/2009MNRAS.400.2050G}
}

@ARTICLE{2026ApJ..1000L..18H,
       author = {{Hviding}, Raphael E. and {de Graaff}, Anna and {Liu}, Hanpu and {Goulding}, Andy D. and {Ma}, Yilun and {Greene}, Jenny E. and {Boogaard}, Leindert A. and {Bunker}, Andrew J. and {Cleri}, Nikko J. and {Franx}, Marijn and et al.},
        title = "{The X-Ray Dot: Exotic Dust or a Late-stage Little Red Dot?}",
      journal = {\apjl},
         year = 2026,
        month = mar,
       volume = {1000},
       number = {1},
          eid = {L18},
        pages = {L18},
          doi = {10.3847/2041-8213/ae4c88},
archivePrefix = {arXiv},
       eprint = {2601.09778},
 primaryClass = {astro-ph.GA},
       adsurl = {https://ui.adsabs.harvard.edu/abs/2026ApJ..1000L..18H}
}

@ARTICLE{2026NatAs..10.1261I,
       author = {{Inayoshi}, Kohei and {Ho}, Luis C.},
        title = "{A critical evaluation of the physical nature of the little red dots}",
      journal = {Nature Astronomy},
         year = 2026,
        month = sep,
       volume = {10},
       number = {9},
        pages = {1261-1272},
          doi = {10.1038/s41550-026-02934-2},
       adsurl = {https://ui.adsabs.harvard.edu/abs/2026NatAs..10.1261I}
}

@ARTICLE{2025ApJ...980L..27I,
       author = {{Inayoshi}, Kohei and {Maiolino}, Roberto},
        title = "{Extremely Dense Gas around Little Red Dots and High-redshift Active Galactic Nuclei: A Nonstellar Origin of the Balmer Break and Absorption Features}",
      journal = {\apjl},
         year = 2025,
        month = feb,
       volume = {980},
       number = {2},
          eid = {L27},
        pages = {L27},
          doi = {10.3847/2041-8213/adaebd},
archivePrefix = {arXiv},
       eprint = {2409.07805},
 primaryClass = {astro-ph.GA},
       adsurl = {https://ui.adsabs.harvard.edu/abs/2025ApJ...980L..27I}
}

@ARTICLE{1986ApJ...306..490I,
       author = {{Isobe}, T. and {Feigelson}, E.~D. and {Nelson}, P.~I.},
        title = "{Statistical Methods for Astronomical Data with Upper Limits. II. Correlation and Regression}",
      journal = {\apj},
         year = 1986,
        month = jul,
       volume = {306},
        pages = {490},
          doi = {10.1086/164359},
       adsurl = {https://scixplorer.org/abs/1986ApJ...306..490I}
}

@ARTICLE{2026MNRAS.545f2235J,
       author = {{Ji}, Xihan and {D'Eugenio}, Francesco and {Juod{\v{z}}balis}, Ignas and {Walton}, Dominic J. and {Fabian}, Andrew C. and {Maiolino}, Roberto and {Ramos Almeida}, Cristina and {Acosta Pulido}, Jose A. and {Belokurov}, Vasily A. and {Isobe}, Yuki and et al.},
        title = "{Lord of LRDs: insights into a 'Little Red Dot' with a low-ionization spectrum at z = 0.1}",
      journal = {\mnras},
         year = 2026,
        month = jan,
       volume = {545},
       number = {3},
          eid = {staf2235},
        pages = {staf2235},
          doi = {10.1093/mnras/staf2235},
archivePrefix = {arXiv},
       eprint = {2507.23774},
 primaryClass = {astro-ph.GA},
       adsurl = {https://scixplorer.org/abs/2026MNRAS.545f2235J}
}

@ARTICLE{2007ApJ...665.1004J,
       author = {{Just}, D.~W. and {Brandt}, W.~N. and {Shemmer}, O. and {Steffen}, A.~T. and {Schneider}, D.~P. and {Chartas}, G. and {Garmire}, G.~P.},
        title = "{The X-Ray Properties of the Most Luminous Quasars from the Sloan Digital Sky Survey}",
      journal = {\apj},
         year = 2007,
        month = aug,
       volume = {665},
       number = {2},
        pages = {1004-1022},
          doi = {10.1086/519990},
archivePrefix = {arXiv},
       eprint = {0705.3059},
 primaryClass = {astro-ph},
       adsurl = {https://ui.adsabs.harvard.edu/abs/2007ApJ...665.1004J}
}

@ARTICLE{1969ApJ...155L..71K,
       author = {{Kellermann}, K.~I. and {Pauliny-Toth}, I.~I.~K.},
        title = "{The Spectra of Opaque Radio Sources}",
      journal = {\apjl},
         year = 1969,
        month = feb,
       volume = {155},
        pages = {L71},
          doi = {10.1086/180305},
       adsurl = {https://scixplorer.org/abs/1969ApJ...155L..71K}
}

@ARTICLE{2012ARA&A..50..531K,
       author = {{Kennicutt}, Robert C. and {Evans}, Neal J.},
        title = "{Star Formation in the Milky Way and Nearby Galaxies}",
      journal = {\araa},
         year = 2012,
        month = sep,
       volume = {50},
        pages = {531-608},
          doi = {10.1146/annurev-astro-081811-125610},
archivePrefix = {arXiv},
       eprint = {1204.3552},
 primaryClass = {astro-ph.GA},
       adsurl = {https://ui.adsabs.harvard.edu/abs/2012ARA&A..50..531K}
}

@ARTICLE{2025MNRAS.544.3407K,
       author = {{Kido}, Daisaburo and {Ioka}, Kunihito and {Hotokezaka}, Kenta and {Inayoshi}, Kohei and {Irwin}, Christopher M.},
        title = "{Black hole envelopes in Little Red Dots}",
      journal = {\mnras},
         year = 2025,
        month = dec,
       volume = {544},
       number = {4},
        pages = {3407-3416},
          doi = {10.1093/mnras/staf1898},
archivePrefix = {arXiv},
       eprint = {2505.06965},
 primaryClass = {astro-ph.HE},
       adsurl = {https://ui.adsabs.harvard.edu/abs/2025MNRAS.544.3407K}
}

@ARTICLE{2008MNRAS.390..847L,
       author = {{Laor}, Ari and {Behar}, Ehud},
        title = "{On the origin of radio emission in radio-quiet quasars}",
      journal = {\mnras},
         year = 2008,
        month = oct,
       volume = {390},
       number = {2},
        pages = {847-862},
          doi = {10.1111/j.1365-2966.2008.13806.x},
archivePrefix = {arXiv},
       eprint = {0808.0637},
 primaryClass = {astro-ph},
       adsurl = {https://ui.adsabs.harvard.edu/abs/2008MNRAS.390..847L}
}

@ARTICLE{2025ApJ...980L..34L,
       author = {{Lin}, Ruqiu and {Zheng}, Zhen-Ya and {Jiang}, Chunyan and {Yuan}, Fang-Ting and {Ho}, Luis C. and {Wang}, Junxian and {Jiang}, Linhua and {Rhoads}, James E. and {Malhotra}, Sangeeta and {Barrientos}, L. Felipe and et al.},
        title = "{Discovery of Local Analogs to JWST's Little Red Dots}",
      journal = {\apjl},
         year = 2025,
        month = feb,
       volume = {980},
       number = {2},
          eid = {L34},
        pages = {L34},
          doi = {10.3847/2041-8213/adaaf1},
archivePrefix = {arXiv},
       eprint = {2412.08396},
 primaryClass = {astro-ph.GA},
       adsurl = {https://ui.adsabs.harvard.edu/abs/2025ApJ...980L..34L}
}

@ARTICLE{2026ApJ...997..364L,
       author = {{Lin}, Xiaojing and {Fan}, Xiaohui and {Cai}, Zheng and {Bian}, Fuyan and {Liu}, Hanpu and {Sun}, Fengwu and {Ma}, Yilun and {Greene}, Jenny E. and {Strauss}, Michael A. and {Green}, Richard and et al.},
        title = "{The Discovery of Little Red Dots in the Local Universe: Signatures of Cool Gas Envelopes}",
      journal = {\apj},
         year = 2026,
        month = feb,
       volume = {997},
       number = {2},
          eid = {364},
        pages = {364},
          doi = {10.3847/1538-4357/ae2bdf},
archivePrefix = {arXiv},
       eprint = {2507.10659},
 primaryClass = {astro-ph.GA},
       adsurl = {https://ui.adsabs.harvard.edu/abs/2026ApJ...997..364L}
}

@ARTICLE{2026ApJ..1012...75L,
  author = {{Lin}, Xiaojing and {Fan}, Xiaohui and {Cai}, Zheng and {Liu}, Yichen and {Sun}, Fengwu and {Bian}, Fuyan and {Li}, Mingyu and {Mao}, Junjie and {Greene}, Jenny E. and {Liu}, Hanpu and {Li}, Jiaxuan and {Liu}, Weizhe and {Ma}, Yilun and {Sun}, Zechang and {Zhang}, Zijian},
  title = {{(LRDs)$^2$: The Low-Redshift Little Red Dots Survey. II. DESI DR1 Sample}},
  journal = {\apj},
  year = {2026},
  volume = {1012},
  number = {1},
  eid = {75},
  pages = {75},
  doi = {10.3847/1538-4357/aeac19},
  eprint = {2605.21574},
  archiveprefix = {arXiv},
  primaryclass = {astro-ph.GA}
}

@ARTICLE{2024ApJ...976L..24M,
       author = {{Madau}, Piero and {Haardt}, Francesco},
        title = "{X-Ray Weak Active Galactic Nuclei from Super-Eddington Accretion onto Infant Black Holes}",
      journal = {\apjl},
         year = 2024,
        month = dec,
       volume = {976},
       number = {2},
          eid = {L24},
        pages = {L24},
          doi = {10.3847/2041-8213/ad90e1},
archivePrefix = {arXiv},
       eprint = {2410.00417},
 primaryClass = {astro-ph.GA},
       adsurl = {https://ui.adsabs.harvard.edu/abs/2024ApJ...976L..24M}
}

@ARTICLE{2026A&A...714A.276M,
  author = {{Madau}, Piero and {Maiolino}, Roberto},
  title = {Little red dots as obscured little blue dots: A super-Eddington unification model},
  journal = {\aap},
  year = {2026},
  volume = {714},
  eid = {A276},
  pages = {A276},
  doi = {10.1051/0004-6361/202659606},
  eprint = {2602.22386},
  archiveprefix = {arXiv},
  primaryclass = {astro-ph.GA}
}

@ARTICLE{2026arXiv260906239M,
       author = {{Madau}, Piero and {Maiolino}, Roberto and {D'Eugenio}, Francesco},
        title = "{Connecting the little dots in polarized light}",
      journal = {arXiv e-prints},
         year = 2026,
        month = sep,
          eid = {arXiv:2609.06239},
        pages = {arXiv:2609.06239},
          doi = {10.48550/arXiv.2609.06239},
archivePrefix = {arXiv},
       eprint = {2609.06239},
 primaryClass = {astro-ph.GA},
       adsurl = {https://ui.adsabs.harvard.edu/abs/2026arXiv260906239M}
}

@ARTICLE{2025MNRAS.538.1921M,
       author = {{Maiolino}, Roberto and {Risaliti}, Guido and {Signorini}, Matilde and {Trefoloni}, Bartolomeo and {Juod{\v{z}}balis}, Ignas and {Scholtz}, Jan and {{\"U}bler}, Hannah and {D'Eugenio}, Francesco and {Carniani}, Stefano and {Fabian}, Andy and et al.},
        title = "{JWST meets Chandra: a large population of Compton thick, feedback-free, and intrinsically X-ray weak AGN, with a sprinkle of SNe}",
      journal = {\mnras},
         year = 2025,
        month = apr,
       volume = {538},
       number = {3},
        pages = {1921-1943},
          doi = {10.1093/mnras/staf359},
archivePrefix = {arXiv},
       eprint = {2405.00504},
 primaryClass = {astro-ph.GA},
       adsurl = {https://ui.adsabs.harvard.edu/abs/2025MNRAS.538.1921M}
}

@ARTICLE{2024ApJ...963..129M,
       author = {{Matthee}, Jorryt and {Naidu}, Rohan P. and {Brammer}, Gabriel and {Chisholm}, John and {Eilers}, Anna-Christina and {Goulding}, Andy and {Greene}, Jenny and {Kashino}, Daichi and {Labbe}, Ivo and {Lilly}, Simon J. and et al.},
        title = "{Little Red Dots: An Abundant Population of Faint Active Galactic Nuclei at z {\ensuremath{\sim}} 5 Revealed by the EIGER and FRESCO JWST Surveys}",
      journal = {\apj},
         year = 2024,
        month = mar,
       volume = {963},
       number = {2},
          eid = {129},
        pages = {129},
          doi = {10.3847/1538-4357/ad2345},
archivePrefix = {arXiv},
       eprint = {2306.05448},
 primaryClass = {astro-ph.GA},
       adsurl = {https://ui.adsabs.harvard.edu/abs/2024ApJ...963..129M}
}

@ARTICLE{2026A&A...706A.372M,
       author = {{Mazzolari}, G. and {Gilli}, R. and {Maiolino}, R. and {Prandoni}, I. and {Delvecchio}, I. and {Norman}, C. and {Jim{\'e}nez-Andrade}, E.~F. and {Belladitta}, S. and {Vito}, F. and {Momjian}, E. and et al.},
        title = "{The radio properties of the JWST-discovered AGN}",
      journal = {\aap},
         year = 2026,
        month = feb,
       volume = {706},
          eid = {A372},
        pages = {A372},
          doi = {10.1051/0004-6361/202453317},
archivePrefix = {arXiv},
       eprint = {2412.04224},
 primaryClass = {astro-ph.GA},
       adsurl = {https://ui.adsabs.harvard.edu/abs/2026A&A...706A.372M}
}

@ARTICLE{1983ApJ...270..119M,
       author = {{Morrison}, R. and {McCammon}, D.},
        title = "{Interstellar photoelectric absorption cross sections, 0.03-10 keV.}",
      journal = {\apj},
         year = 1983,
        month = jul,
       volume = {270},
        pages = {119-122},
          doi = {10.1086/161102},
       adsurl = {https://scixplorer.org/abs/1983ApJ...270..119M}
}

@ARTICLE{2011ApJ...737...67M,
       author = {{Murphy}, E.~J. and {Condon}, J.~J. and {Schinnerer}, E. and {Kennicutt}, R.~C. and {Calzetti}, D. and {Armus}, L. and {Helou}, G. and {Turner}, J.~L. and {Aniano}, G. and {Beir{\~a}o}, P. and et al.},
        title = "{Calibrating Extinction-free Star Formation Rate Diagnostics with 33 GHz Free-free Emission in NGC 6946}",
      journal = {\apj},
         year = 2011,
        month = aug,
       volume = {737},
       number = {2},
          eid = {67},
        pages = {67},
          doi = {10.1088/0004-637X/737/2/67},
archivePrefix = {arXiv},
       eprint = {1105.4877},
 primaryClass = {astro-ph.CO},
       adsurl = {https://ui.adsabs.harvard.edu/abs/2011ApJ...737...67M}
}

@ARTICLE{2026Natur.656..329N,
       author = {{Naidu}, Rohan P. and {Matthee}, Jorryt and {Katz}, Harley and {de Graaff}, Anna and {Oesch}, Pascal A. and {Smith}, Aaron and {Greene}, Jenny E. and {Brammer}, Gabriel and {Weibel}, Andrea and {Hviding}, Raphael and et al.},
        title = "{A gas-enshrouded and gas-reddened black hole at cosmic dawn}",
      journal = {\nat},
         year = 2026,
        month = aug,
       volume = {656},
       number = {8127},
        pages = {329-333},
          doi = {10.1038/s41586-026-10846-4},
archivePrefix = {arXiv},
       eprint = {2503.16596},
 primaryClass = {astro-ph.GA},
       adsurl = {https://ui.adsabs.harvard.edu/abs/2026Natur.656..329N}
}

@ARTICLE{2024ApJ...976...96P,
       author = {{Pacucci}, Fabio and {Narayan}, Ramesh},
        title = "{Mildly Super-Eddington Accretion onto Slowly Spinning Black Holes Explains the X-Ray Weakness of the Little Red Dots}",
      journal = {\apj},
         year = 2024,
        month = nov,
       volume = {976},
       number = {1},
          eid = {96},
        pages = {96},
          doi = {10.3847/1538-4357/ad84f7},
archivePrefix = {arXiv},
       eprint = {2407.15915},
 primaryClass = {astro-ph.HE},
       adsurl = {https://ui.adsabs.harvard.edu/abs/2024ApJ...976...96P}
}

@ARTICLE{2026arXiv260514233P,
       author = {{Park}, Kevin and {Torralba}, Alberto and {Matthee}, Jorryt and {Mascia}, Sara and {Haiman}, Zolt{\'a}n and {Naidu}, Rohan P. and {de Graaff}, Anna},
        title = "{A new sample of Little Red Dots at $z<0.45$ in DESI DR1: Broad Balmer lines, low ionization spectrum and no variability}",
      journal = {arXiv e-prints},
         year = 2026,
        month = may,
          eid = {arXiv:2605.14233},
        pages = {arXiv:2605.14233},
          doi = {10.48550/arXiv.2605.14233},
archivePrefix = {arXiv},
       eprint = {2605.14233},
 primaryClass = {astro-ph.GA},
       adsurl = {https://ui.adsabs.harvard.edu/abs/2026arXiv260514233P}
}

@ARTICLE{2026A&A...712A.171R,
       author = {{Ramos-Ceja}, M.~E. and {Lamer}, G. and {Salvato}, M. and {Merloni}, A. and {Sanders}, J.~S. and {Georgakakis}, A. and {Liu}, T. and {Bulbul}, E. and {Buchner}, J. and {Dennerl}, K. and et al.},
        title = "{The SRG/eROSITA All-Sky Survey DR2: Cumulative X-ray catalogues from the first three surveys and multi-wavelength counterparts in the western Galactic hemisphere}",
      journal = {\aap},
         year = 2026,
        month = aug,
       volume = {712},
          eid = {A171},
        pages = {A171},
          doi = {10.1051/0004-6361/202660385},
archivePrefix = {arXiv},
       eprint = {2607.27772},
 primaryClass = {astro-ph.HE},
       adsurl = {https://ui.adsabs.harvard.edu/abs/2026A&A...712A.171R}
}

@ARTICLE{2026A&A...707L..17R,
       author = {{Rodriguez}, L.~F. and {Mirabel}, I.~F.},
        title = "{Radio detection of a local little red dot}",
      journal = {\aap},
         year = 2026,
        month = mar,
       volume = {707},
          eid = {L17},
        pages = {L17},
          doi = {10.1051/0004-6361/202558326},
archivePrefix = {arXiv},
       eprint = {2512.03331},
 primaryClass = {astro-ph.GA},
       adsurl = {https://ui.adsabs.harvard.edu/abs/2026A&A...707L..17R}
}

@ARTICLE{2026Natur.649..574R,
       author = {{Rusakov}, V. and {Watson}, D. and {Nikopoulos}, G.~P. and {Brammer}, G. and {Gottumukkala}, R. and {Harvey}, T. and {Heintz}, K.~E. and {Damgaard}, R. and {Sim}, S.~A. and {Sneppen}, A. and et al.},
        title = "{Little red dots as young supermassive black holes in dense ionized cocoons}",
      journal = {\nat},
         year = 2026,
        month = jan,
       volume = {649},
       number = {8097},
        pages = {574-579},
          doi = {10.1038/s41586-025-09900-4},
archivePrefix = {arXiv},
       eprint = {2503.16595},
 primaryClass = {astro-ph.GA},
       adsurl = {https://ui.adsabs.harvard.edu/abs/2026Natur.649..574R}
}

@ARTICLE{2025ApJ...989L..30S,
 author = {{Sacchi}, Andrea and {Bogd\'an}, \'Akos},
 title = {{Chandra Rules Out Super-Eddington Accretion Models for Little Red Dots}},
 journal = {\apjl}, year = {2025}, volume = {989}, pages = {L30},
 doi = {10.3847/2041-8213/adf5c8}
}

@ARTICLE{2026arXiv260920913T,
       author = {{Tanaka}, Takumi S. and {Inayoshi}, Kohei and {Yan}, Zu and {Kiyota}, Tomokazu and {Harikane}, Yuichi and {Silverman}, John D.},
        title = "{Free-Free Radio Emission from Little Red Dots as a Probe of Ionized Gas}",
      journal = {arXiv e-prints},
         year = 2026,
        month = sep,
          eid = {arXiv:2609.20913},
        pages = {arXiv:2609.20913},
          doi = {10.48550/arXiv.2609.20913},
archivePrefix = {arXiv},
       eprint = {2609.20913},
 primaryClass = {astro-ph.GA},
       adsurl = {https://ui.adsabs.harvard.edu/abs/2026arXiv260920913T}
}

@ARTICLE{2003ApJ...583..145T,
       author = {{Terashima}, Yuichi and {Wilson}, Andrew S.},
        title = "{Chandra Snapshot Observations of Low-Luminosity Active Galactic Nuclei with a Compact Radio Source}",
      journal = {\apj},
         year = 2003,
        month = jan,
       volume = {583},
       number = {1},
        pages = {145-158},
          doi = {10.1086/345339},
archivePrefix = {arXiv},
       eprint = {astro-ph/0209607},
 primaryClass = {astro-ph},
       adsurl = {https://scixplorer.org/abs/2003ApJ...583..145T}
}

@ARTICLE{2024A&A...682A..35T,
       author = {{Tub{\'\i}n-Arenas}, Dus{\'a}n and {Krumpe}, Mirko and {Lamer}, Georg and {Haase}, Jonas and {Sanders}, Jeremy and {Brunner}, Hermann and {Homan}, David and {Schwope}, Axel and {Georgakakis}, Antonis and {Poppenhaeger}, Katja and et al.},
        title = "{The eROSITA upper limits. Description and access to the data}",
      journal = {\aap},
         year = 2024,
        month = feb,
       volume = {682},
          eid = {A35},
        pages = {A35},
          doi = {10.1051/0004-6361/202346773},
archivePrefix = {arXiv},
       eprint = {2401.17305},
 primaryClass = {astro-ph.HE},
       adsurl = {https://ui.adsabs.harvard.edu/abs/2024A&A...682A..35T}
}

@ARTICLE{2026arXiv261134144W,
       author = {{Wang}, Ailing and {An}, Tao and {Lin}, Ruqiu},
        title = "{Radio Emission From Low-redshift Little Red Dots}",
      journal = {arXiv e-prints},
         year = 2026,
        month = nov,
          eid = {arXiv:2611.34144},
        pages = {arXiv:2611.34144},
          doi = {10.48550/arXiv.2611.34144},
archivePrefix = {arXiv},
       eprint = {2611.34144},
 primaryClass = {astro-ph.GA},
       adsurl = {https://scixplorer.org/abs/2026arXiv261134144W}
}

@ARTICLE{2026arXiv261020709W,
  author = {{Wang}, Zihao and {Inayoshi}, Kohei},
  title = {How Little Red Dots Turn Blue: Evolution of Kelvin-Helmholtz Contracting Black Hole Envelopes and Observational Diagnostics},
  journal = {arXiv e-prints},
  year = {2026},
  eid = {arXiv:2610.20709},
  pages = {arXiv:2610.20709},
  doi = {10.48550/arXiv.2610.20709},
  archiveprefix = {arXiv},
  eprint = {2610.20709},
  primaryclass = {astro-ph.GA}
}

@ARTICLE{2024ApJ...974L..26Y,
       author = {{Yue}, Minghao and {Eilers}, Anna-Christina and {Ananna}, Tonima Tasnim and {Panagiotou}, Christos and {Kara}, Erin and {Miyaji}, Takamitsu},
        title = "{Stacking X-Ray Observations of ``Little Red Dots'': Implications for Their Active Galactic Nucleus Properties}",
      journal = {\apjl},
         year = 2024,
        month = oct,
       volume = {974},
       number = {2},
          eid = {L26},
        pages = {L26},
          doi = {10.3847/2041-8213/ad7eba},
archivePrefix = {arXiv},
       eprint = {2404.13290},
 primaryClass = {astro-ph.GA},
       adsurl = {https://ui.adsabs.harvard.edu/abs/2024ApJ...974L..26Y}
}

@ARTICLE{2026ApJ..1010..232Z,
  author = {{Zhou}, Shuying and {Sun}, Mouyuan and {Ji}, Xihan and {Li}, Ya-Ping and {Ho}, Luis C. and {Maiolino}, Roberto and {Cai}, Zhen-Yi and {Feng}, Hai-Cheng and {Fu}, Manqi and {Gu}, Wei-Min and {Liu}, Tong and {Wang}, Junfeng and {Wu}, Jianfeng and {Xue}, Yongquan},
  title = {Little Red Dots as Supermassive Counterparts of SS 433: A Hyper-Eddington Accretion Framework},
  journal = {\apj},
  year = {2026},
  volume = {1010},
  number = {2},
  eid = {232},
  pages = {232},
  doi = {10.3847/1538-4357/aea84a}
}

@ARTICLE{2026arXiv261124387M,
  author = {Mazzolari, Giovanni and {\"U}bler, Hannah and Blomfield, Grace E. V. and Brusa, Marcella and Chen, Jianhang and Davies, Ric and D'Eugenio, Francesco and Eisenhauer, Frank and Genzel, Reinhard and Gilli, Roberto and Gilmer, Yannick and Jain, Shweta and Ji, Xihan and Juodzbalis, Ignas and Lal, Dharam V. and Lin, Xiaojing and Maiolino, Roberto and Mignoli, Marco and Pannikkote, Meghana and Parlanti, Eleonora and Prandoni, Isabella and Rodriguez-Amber, Karla and Shimizu, Taro and Tozzi, Giulia and Trefoloni, Bartolomeo},
  title = {{Radio emission from a local Little Red Dot: a challenge to the ionized cocoon scenario}},
  journal = {arXiv e-prints},
  year = {2026},
  month = nov,
  pages = {arXiv:2611.24387},
  archivePrefix = {arXiv},
  eprint = {2611.24387},
  doi = {10.48550/arXiv.2611.24387}
}

@ARTICLE{2026ApJ..1000L...4C,
  author = {Cantiello, M. and Hassan, J. B. and Perna, R. and Armitage, P. J. and Begelman, M. C. and Jiang, Y.-F. and Ryu, T. and Townsend, R. H. D.},
  title = {{Pulsational Instability of Quasi-stars: Interpreting the Variability of Little Red Dots}},
  journal = {\apjl},
  year = {2026},
  volume = {1000},
  pages = {L4},
  doi = {10.3847/2041-8213/ae4729},
  archivePrefix = {arXiv},
  eprint = {2512.17997}
}

@ARTICLE{2026arXiv260604711C,
  author = {Chen, Chang-Hao and Shangguan, Jinyi and Ho, Luis C. and Zhang, Zijian and Inayoshi, Kohei and Li, Ruancun},
  title = {{ABCD: The Nuclear Structure of the Little Red Dots Revealted through Absorption, Break, Continuum, and Decrement}},
  journal = {arXiv e-prints},
  year = {2026},
  pages = {arXiv:2606.04711},
  archivePrefix = {arXiv},
  eprint = {2606.04711},
  doi = {10.48550/arXiv.2606.04711}
}

\end{document}